\documentclass[a4paper,prx,superscriptaddress,twocolumn,longbibliography]{revtex4-2}
\usepackage{microtype}  
\usepackage{silence}
\usepackage[utf8]{inputenc}
\usepackage[english]{babel}
\usepackage[pdftex,dvipsnames]{xcolor}     
\usepackage{graphicx}
\usepackage{amsmath,amssymb}
\usepackage{amsfonts}
\usepackage{mathtools}
\usepackage{braket}
\renewcommand{\eqref}[1]{(\ref{#1})}

\usepackage{titlesec}
\titleformat*{\section}{\raggedright\bfseries\sffamily\large}
\titleformat*{\subsection}{\raggedright\bfseries\sffamily}
\titleformat*{\subsubsection}{\raggedright\bfseries\sffamily}

\makeatletter
\renewcommand{\fnum@figure}{\textbf{Fig.~\thefigure}}
\makeatother
\usepackage{caption}
\usepackage{bm}
\renewcommand{\vec}{\ensuremath{\bm}}

\renewcommand{\Im}{\text{Im}}
\renewcommand{\Re}{\text{Re}}
\definecolor{bleu}{RGB}{0,47,108}
\usepackage{hyperref}
\hypersetup{colorlinks,citecolor={blue},linkcolor={red},urlcolor={red}}
\renewcommand{\eqref}[1]{(\ref{#1})}
\usepackage{enumitem}
\usepackage{pgfornament}
\usepackage{empheq}

\usepackage{xargs} 
\usepackage[colorinlistoftodos,prependcaption,textsize=footnotesize]{todonotes}
\newcommandx{\unsure}[2][1=]{\todo[linecolor=red,backgroundcolor=red!25,bordercolor=red,#1]{#2}}
\newcommandx{\change}[2][1=]{\todo[linecolor=blue,backgroundcolor=blue!25,bordercolor=blue,#1]{#2}}
\newcommandx{\info}[2][1=]{\todo[linecolor=OliveGreen,backgroundcolor=OliveGreen!25,bordercolor=OliveGreen,#1]{#2}}
\newcommandx{\improvement}[2][1=]{\todo[linecolor=Plum,backgroundcolor=Plum!25,bordercolor=Plum,#1]{#2}}
\newcommandx{\thiswillnotshow}[2][1=]{\todo[disable,#1]{#2}}

\DeclareMathOperator{\Tr}{Tr}
\newcommand{\PRLsep}{\noindent\makebox[\linewidth]{\resizebox{0.3333\linewidth}{1pt}{$\bullet$}}\bigskip}

\usepackage{tikz}
\usepackage{tikz-feynman,contour}
\usetikzlibrary{decorations.pathmorphing,decorations.markings,trees, arrows.meta}

\tikzset{modulon/.style={decorate, decoration={snake, amplitude=.4mm, segment length=1.5mm, pre length=.5mm, post length=.5mm},double}}

\tikzset{exact/.style={double,double distance=0.2ex,thick,with arrow=0.5,arrow size=0.15em}}

\newcommand{\exact}{
  \begin{tikzpicture}[baseline=(b.base)]
    \begin{feynman}
      \vertex (a) {};
      \vertex [right=1.2cm of a] (b);
      \diagram* {
        (a) -- [exact] (b)
      };
    \end{feynman}
  \end{tikzpicture}
}

\newcommand{\exactOne}{
  \begin{tikzpicture}[baseline=(b.base)]
    \begin{feynman}
      \vertex (a) {};
      \vertex [right=0.6cm of a] (b);
      \vertex [right=0.6cm of b] (c);
      \vertex [above right=0.8cm of b] (p);
      \diagram* {
        (a) -- [exact] (b) -- [exact] (c),
        (b) -- [photon,black] (p),
      };
      \node [right=0.6cm of a, dot];
    \end{feynman}
  \end{tikzpicture}
}

\newcommand{\exactMinOne}{
  \begin{tikzpicture}[baseline=(b.base)]
    \begin{feynman}
      \vertex (a) {};
      \vertex [right=0.6cm of a] (b);
      \vertex [right=0.6cm of b] (c);
      \vertex [above left=0.8cm of b] (p);
      \diagram* {
        (a) -- [exact] (b) -- [exact] (c),
        (b) -- [photon,black] (p),
      };
      \node [right=0.6cm of a, dot];
    \end{feynman}
  \end{tikzpicture}
}

\newcommand{\EELSZero}{
  \begin{tikzpicture}[baseline=(b.base)]
    \begin{feynman}
      \vertex (a) {};
      \vertex [right=1.2cm of a] (b);
      \diagram* {
        (a) -- [fermion] (b),
      };
    \end{feynman}
  \end{tikzpicture}
}

\newcommand{\EELSZeroTwo}{
  \begin{tikzpicture}[baseline=(b.base)]
    \begin{feynman}
      \vertex (a) {};
      \vertex [right=0.6cm of a] (b);
      \vertex [right=0.6cm of b] (c);
      \vertex [right=0.6cm of c] (d) {};
      \vertex [above right=0.8cm of b] (p1);
      \vertex [above left=0.8cm of c] (p2);
      \diagram* {
        (a) -- [fermion] (b) -- [fermion](c) -- [fermion] (d),
        (b) -- [photon,black] (p1),
        (c) -- [photon,black] (p2),
      };
      \node [dot] at (b);
      \node [dot] at (c);
    \end{feynman}
  \end{tikzpicture}
}

\newcommand{\EELSOne}{
  \begin{tikzpicture}[baseline=(b.base)]
    \begin{feynman}
      \vertex (a) {};
      \vertex [right=0.6cm of a] (b);
      \vertex [right=0.6cm of b] (c) {};
      \vertex [above right=0.8cm of b] (p) {};
      \diagram* {
        (a) -- [fermion] (b) -- [fermion] (c),
        (b) -- [photon,black] (p),
      };
      \node [right=0.6cm of a, dot];
    \end{feynman}
  \end{tikzpicture}
}

\newcommand{\EELSOneTwo}{
  \begin{tikzpicture}[baseline=(b.base)]
    \begin{feynman}
      \vertex (a) {};
      \vertex [right=0.6cm of a] (b);
      \vertex [right=0.6cm of b] (c);
      \vertex [right=0.6cm of c] (d);
      \vertex [right=0.6cm of d] (e) {};
      \vertex [above right=0.8cm of b] (p1);
      \vertex [above right=0.8cm of c] (p2);
      \vertex [above left=0.8cm of d] (p3);
      \diagram* {
        (a) -- [fermion](b) -- [fermion](c) -- [fermion](d) -- [fermion](e),
        (b) -- [photon,black] (p1),
        (c) -- [photon,black] (p2),
        (d) -- [photon,black] (p3),
      };
      \node [dot] at (b);
      \node [dot] at (c);
      \node [dot] at (d);
    \end{feynman}
  \end{tikzpicture}
}

\newcommand{\EELSMinOne}{
  \begin{tikzpicture}[baseline=(b.base)]
    \begin{feynman}
      \vertex (a) {};
      \vertex [right=0.6cm of a] (b);
      \vertex [right=0.6cm of b] (c) {};
      \vertex [above left=0.8cm of b] (p) {};
      \diagram* {
        (a) -- [fermion] (b) -- [fermion] (c),
        (b) -- [photon,black] (p),
      };
      \node [right=0.6cm of a, dot];
    \end{feynman}
  \end{tikzpicture}
}

\newcommand{\EELSMinOneTwo}{
  \begin{tikzpicture}[baseline=(b.base)]
    \begin{feynman}
      \vertex (a) {};
      \vertex [right=0.6cm of a] (b);
      \vertex [right=0.6cm of b] (c);
      \vertex [right=0.6cm of c] (d);
      \vertex [right=0.6cm of d] (e) {};
      \vertex [above left=0.8cm of b] (p1);
      \vertex [above right=0.8cm of c] (p2);
      \vertex [above left=0.8cm of d] (p3);
      \diagram* {
        (a) -- [fermion](b) -- [fermion](c) -- [fermion](d) -- [fermion](e),
        (b) -- [photon,black] (p1),
        (c) -- [photon,black] (p2),
        (d) -- [photon,black] (p3),
      };
      \node [dot] at (b);
      \node [dot] at (c);
      \node [dot] at (d);
    \end{feynman}
  \end{tikzpicture}
}

\newcommand{\PINEMZero}{
  \begin{tikzpicture}[baseline=(b.base)]
    \begin{feynman}
      \vertex (a) {};      
      \vertex [right=1.2cm of a] (c);
      \diagram* {
        (a) -- [modulon](c),
      };
      \node [right=0.6cm of a]{$\blacktriangleright$} (b);
    \end{feynman}
  \end{tikzpicture}
}

\newcommand{\PINEMZeroTwo}{
  \begin{tikzpicture}[baseline=(b.base)]
    \begin{feynman}
      \vertex (a) {};
      \vertex [right=0.9cm of a] (b);
      \vertex [right=1.5cm of a] (c);
      \vertex [right=2.1cm of a] (d);      
      \vertex [above left=0.8cm of b] (p1);
      \vertex [above right=0.8cm of c] (p2);
      \diagram* {
        (a) -- [modulon](d),
        (b) -- [photon,black] (p1),
        (c) -- [photon,black] (p2),
      };
      \node [dot] at (b);
      \node [dot] at (c);
      \node [right=0.6cm of a]{$\blacktriangleright$};      
      \node [right=1.2cm of a]{$\blacktriangleright$};
      \node [right=1.8cm of a]{$\blacktriangleright$};
    \end{feynman}
  \end{tikzpicture}
}

\newcommand{\PINEMOne}{
  \begin{tikzpicture}[baseline=(b.base)]
    \begin{feynman}
      \vertex (a) {};
      \vertex [right=0.9cm of a] (b);
      \vertex [above right=0.8cm of b] (p);
      \vertex [right=0.6cm of b] (c);
      \diagram* {
        (a) -- [modulon] (c),
        (b) -- [photon,black] (p),
      };
      \node [right=0.9cm of a, dot];
      \node [right=0.6cm of a]{$\blacktriangleright$};      
      \node [right=1.2cm of a]{$\blacktriangleright$};
    \end{feynman}
  \end{tikzpicture}
}

\newcommand{\PINEMOneTwo}{
  \begin{tikzpicture}[baseline=(b.base)]
    \begin{feynman}
      \vertex (a) {};
      \node [right=0.9cm of a, dot] (b);
      \node [right=1.5cm of a, dot] (c);
      \node [right=2.1cm of a, dot] (d);
      \vertex [right=2.7cm of a] (e);      
      \vertex [above right=0.8cm of b] (p1);
      \vertex [above left=0.8cm of c] (p2);
      \vertex [above right=0.8cm of d] (p3);
      \diagram* {
        (a) -- [modulon](e),
        (b) -- [photon,black] (p1),
        (c) -- [photon,black] (p2),
        (d) -- [photon,black] (p3),
      };
      \node [right=0.9cm of a, dot];
      \node [right=1.5cm of a, dot];
      \node [right=2.1cm of a, dot];
      \node [right=0.6cm of a]{$\blacktriangleright$};      
      \node [right=1.2cm of a]{$\blacktriangleright$};
      \node [right=1.8cm of a]{$\blacktriangleright$};
      \node [right=2.4cm of a]{$\blacktriangleright$};
    \end{feynman}
  \end{tikzpicture}
}

\newcommand{\PINEMMinOne}{
  \begin{tikzpicture}[baseline=(b.base)]
    \begin{feynman}
      \vertex (a) {};
      \vertex [right=0.9cm of a] (b);
      \vertex [above left=0.8cm of b] (p);
      \vertex [right=0.6cm of b] (c);
      \diagram* {
        (a) -- [modulon] (c),
        (b) -- [photon,black] (p),
      };
      \node [right=0.9cm of a, dot];
      \node [right=0.6cm of a]{$\blacktriangleright$};      
      \node [right=1.2cm of a]{$\blacktriangleright$};
    \end{feynman}
  \end{tikzpicture}
}

\newcommand{\PINEMMinOneTwo}{
  \begin{tikzpicture}[baseline=(b.base)]
    \begin{feynman}
      \vertex (a) {};
      \node [right=0.9cm of a, dot] (b);
      \node [right=1.5cm of a, dot] (c);
      \node [right=2.1cm of a, dot] (d);
      \vertex [right=2.7cm of a] (e);      
      \vertex [above left=0.8cm of b] (p1);
      \vertex [above left=0.8cm of c] (p2);
      \vertex [above right=0.8cm of d] (p3);
      \diagram* {
        (a) -- [modulon](e),
        (b) -- [photon,black] (p1),
        (c) -- [photon,black] (p2),
        (d) -- [photon,black] (p3),
      };
      \node [right=0.9cm of a, dot];
      \node [right=1.5cm of a, dot];
      \node [right=2.1cm of a, dot];
      \node [right=0.6cm of a]{$\blacktriangleright$};      
      \node [right=1.2cm of a]{$\blacktriangleright$};
      \node [right=1.8cm of a]{$\blacktriangleright$};
      \node [right=2.4cm of a]{$\blacktriangleright$};
    \end{feynman}
  \end{tikzpicture}
}

\makeatletter
\newcommand{\fcolon}{%
  \mathrel{\mathpalette\fcolon@\relax}%
}
\newcommand{\fcolon@}[2]{%
  \sbox\z@{$\m@th#1:$}%
  \vbox to\ht\z@{%
    \hbox{$\m@th#1.$}%
    \vss
    \hbox{$\m@th#1.$}%
    \vss
    \hbox{$\m@th#1.$}%
  }%
}
\makeatother

\begin{document}

\title{\sffamily\Large Free electron Ramsey interferometry of bosonic Gaussian states}

\date{\today}

\author{Tom Fraysse}
\affiliation{Université de Toulouse, CNRS, CEMES, Toulouse, France}

\author{Adrien Teurtrie}
\affiliation{Université de Toulouse, CNRS, CEMES, Toulouse, France}

\author{Axel Lubk}
\affiliation{Leibniz Institute for Solid State and Materials Research Dresden, Helmholtzstraße 20, 01069 Dresden, Germany}
\affiliation{Institute of Solid State and Materials Physics, Technische Universität Dresden, 01069 Dresden, Germany}

\author{Mathieu Kociak}
\affiliation{Laboratoire de Physique des Solides, Université Paris-Saclay and CNRS, 91405 Orsay, France }

\author{Florent Houdellier}
\affiliation{Université de Toulouse, CNRS, CEMES, Toulouse, France}

\author{Hugo Lourenço-Martins}\email[]{hugo.lourenco-martins@cnrs.fr}
\affiliation{Université de Toulouse, CNRS, CEMES, Toulouse, France}

\begin{abstract}
Quantum optical states encode their phase properties in the hierarchy of field moments, whose signatures can be imprinted onto a free electron through light-matter interaction. Yet, how these different moments are encoded in the electron wavefunction remains an open question. Here, we investigate this problem for pure Gaussian states (vacuum, coherent, and squeezed vacuum states) by mapping them to the vacuum through symplectic transformations. 
We demonstrate that the symmetrized second-order moment, mean field, and anomalous moment imprint distinct and separable signatures onto the electron wavefunction, namely spontaneous photon emissions, classical Floquet-like modulations, and non-classical $2\omega$ modulations, respectively. We then demonstrate how a Ramsey scheme can disentangle these contributions, thereby enabling the extraction of the optical phase information and the heralded generation of displaced number states. Our formalism can be straightforwardly generalized to arbitrary Gaussian states as well as to a broad class of non-Gaussian states, such as displaced number and generalized squeezed states.
\end{abstract}

\maketitle

\section{Introduction}

Quantum optics has played a pivotal role in the development of the foundations of quantum mechanics, thanks to key experimental breakthroughs such as the measurement of the violation of Bell's inequalities \cite{aspect_experimental_1982} and the observation of the decoherence of a Schrödinger's cat state \cite{brune_observing_1996}. In 2015, quantum optics made an unexpected foray into in a seemingly unrelated field of research: electron microscopy. A paradigm-shifting experiment \cite{feist_quantum_2015} evidenced that when a nanometric fast-electron beam was illuminated by a strong laser pulse of frequency $\omega$, multilevel Rabi oscillations could be triggered, leaving the electrons in a quantum superposition of momentum states $\ket{p_n}=\ket{p_0+n\hbar\omega/v}$, where $n\in\mathbb{Z}$,  $v$ denotes the velocity of the electrons (30-70\% of the speed of light $c$), $m$ its mass and $p_0= m v / \sqrt{1-v^2/c^2}$ is the initial electron momentum. This irruption of such a typical quantum phenomenon in the field of electron microscopy was further appreciated by two theoretical studies  (see \cite{kfir_entanglements_2019,giulio_probing_2019} for more details about the underlying hypothesis) that showed that this electron-light interaction is in fact represented by the S-matrix (for clarity, we only consider a single-mode optical cavity in this problem, but our conclusions remain valid for any polariton \cite{rivera_lightmatter_2020} and can be extended to multimode systems \cite{fabre_modes_2020,di_giulio_electron_2020}):
\begin{equation}\label{EQ:QuantumPINEM_S}
    \hat{S}_\text{Q} = \exp(g_0\hat{b}\hat{a}^\dagger-g_0^*\hat{b}^\dagger\hat{a})
\end{equation}

\noindent where the subscript "Q" marks the quantum treatment of the EM field and $g_0$ is the electron-photon coupling amplitude \cite{kfir_entanglements_2019}. Here, $\hat{a}, \hat{a}^\dagger$ are bosonic annihilation and creation operators of photons with a frequency $\omega$, verifying $[\hat{a},\hat{a}^\dagger]=1$ whereas $\hat{b},\hat{b}^\dagger$ denote the Floquet shift operators \cite{carlsen_modulation_2026} representing the transitions between different momentum states $(\hat{b}^\dagger)^n\ket{p_0}=\ket{p_n}$. Remarkably, \eqref{EQ:QuantumPINEM_S} shares strong similarities with the Jaynes-Cummings model \cite{larson_jaynes-cummings_2021}, a cornerstone of cavity quantum electrodynamics (cQED) \cite{haroche_nobel_2013}. However, contrary to atomic transition operators, the shift operators commute $[\hat{b},\hat{b}^\dagger]=0$, which is in essence a consequence of the absence of a ground state \cite{carruthers_phase_1968,barnett_quantum_2009} - the free-electron energy ladder being effectively infinite ($E_0/\hbar\omega \sim 10^5 \gg 1$ where $E_0$ is the initial electron energy).\\

\begin{figure}
    \centering
    \includegraphics[width=0.9\columnwidth]{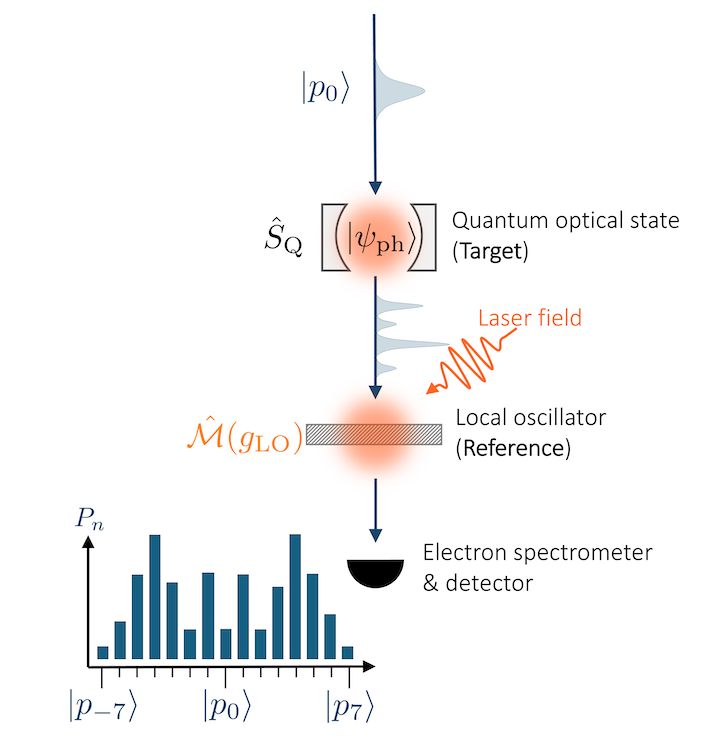}
    \caption{\textbf{Experimental scheme under study}. A free electron Ramsey interferometer is used to probe the amplitude and phase of a quantum optical state.}
   \label{FIG:figure0}
\end{figure}

In this analogy, the free-electron wavefunction $\ket{\psi_e}$ plays the role of the bound orbital of a quantum emitter \cite{garrigou_atomiclike_2025}, with the key advantage that the electron state can be tailored before and after the interaction using the electron-optical elements of the microscope, leaving the potentially entangled cavity state untouched. This tunability gives access to a variety of electron bases, including for instance momentum \cite{feist_high-purity_2020}, energy \cite{feist_cavity-mediated_2022}, or orbital angular momentum states \cite{tavabi_demonstration_2025}. By exploiting this freedom in the choice of post-selection basis, one can e.g., herald a variety of nonclassical cavity states such as Gottesman–Kitaev–Preskill \cite{dahan_creation_2023} and Fock states \cite{arend_electrons_2025}, while also enabling quantum eraser schemes through the control of electron interference \cite{henke_observation_2026,preimesberger_experimental_2026}.

A natural way to change the outgoing electron basis is to let the electron interact with a second laser field, acting as a local oscillator (LO) in a coherent state $\ket{\alpha_\text{LO}}$ with a weak coupling amplitude $g_{0,\text{LO}}\ll 1$, see Fig.~\ref{FIG:figure0}. This operation is described by $\hat{\mathcal{M}}(g_{\text{LO}})=\hat{S}_\text{C}(g_\text{LO})\otimes\text{Id}_\text{ph}$, where $\text{Id}_\text{ph}$ is the identity in photon space and 
\begin{eqnarray}\label{EQ:SemiClassicalPINEM_S}
     \braket{\alpha_\text{LO} \vert  \hat{S}_\text{Q} \vert \alpha_\text{LO}} &\underset{g_0\ll1}{\approx}& \hat{S}_\text{C}(g_\text{LO}) \equiv \exp(g_\text{LO}\hat{b}^\dagger-g_\text{LO}^*\hat{b})\\
    &=&  \sum_{n\in\mathbb{Z}} \underbrace{e^{in\arg(g_\text{LO})} J_n(2\vert g_\text{LO} \vert)}_{\equiv c_n} (\hat{b}^\dagger)^n 
\end{eqnarray}

\noindent with the effective semi-classical coupling amplitude $g_\text{LO}\equiv-g_{0,\text{LO}}\alpha_\text{LO}^*$ and $J_n$ the $n$th-order Bessel function of the first kind. Here, the subscript "C" denotes the classical-field approximation. 
This operation $\hat{\mathcal{M}}(g_\text{LO})$ mixes electron momentum components, thereby converting their relative phases into measurable modulations of the final electron momentum populations $P_n =  \braket{p_n \vert \hat{\rho}^e \vert p_n}$ with $\hat{\rho}^e$ the final electron density matrix - a homodyne detection scheme usually referred to as light--matter Ramsey interferometry \cite{ruppert_light-matter_2017,echternkamp_ramsey-type_2016,bucher_free-electron_2023}.
For a classical target field with a frequency $\omega$ - describable with a semi-classical coupling constant $g_\text{target}$ - this interference enables the retrieval of its phase $\phi_\text{target}=\arg(g_\text{target})\sim \omega t_\text{target}$ and, consequently, the reconstruction of the sub-optical-cycle dynamics of bosonic excitations, as recently demonstrated for plasmon-polaritons \cite{nabben_attosecond_2023,gaida_attosecond_2024}.\\ 

The situation becomes fundamentally richer when the target cavity is in a quantum optical state $\ket{\psi_\text{ph}}$, for the notion of an optical phase operator $\hat{\phi}$ \cite{susskind_quantum_1964,carruthers_phase_1968,barnett_hermitian_1989,pegg_phase_1989,linowski_formal_2023}, and hence the phase of this state $\phi_\text{target}=\braket{\hat{\phi}}_\text{ph}$ is no longer unambiguously  defined. Instead, the phase properties of the optical field are characterized by the hierarchy of normally ordered moments $\braket{(\hat{a}^\dagger)^m\hat{a}^n}_\text{ph}$ that encode the coherence between the different Fock components. This motivates the central question of this work: how are these different moments imprinted onto the electron state, and to what extent can their respective contribution be retrieved from the Ramsey scheme $\hat{\mathcal{M}}(g_{\text{LO}})$?

In this article, we will answer this question for pure Gaussian states $\ket{\psi_\text{ph}}=\ket{\psi_\text{G}}$ i.e. quantum optical states of stellar rank $r^\star(\ket{\psi_\text{G}})=0$ \cite{chabaud_stellar_2020} which are fully characterized by their first and second moments: the mean-field $\braket{\hat{a}}_\text{ph}$, the symmetrized second order moment $\frac{1}{2}\braket{\{\Delta\hat{a},\Delta\hat{a}^\dagger\}}_\text{ph}$ and the anomalous moment $\braket{\Delta \hat{a} \Delta \hat{a}}_\text{ph}$ with $\Delta \hat{a} = \hat{a}-\braket{\hat{a}}_\text{ph}$ and $\{.\}$ the anti-commutator. This choice is motivated by the central role of Gaussian states in continuous-variable quantum information \cite{weedbrook_gaussian_2012, lami_gaussian_2018}. Their robustness to Gaussian noise \cite{wang_quantum_2007} and their experimental accessibility - i.e. they can be easily generated using lasers, nonlinear optical processes, and passive optical elements \cite{weedbrook_gaussian_2012} - make them promising candidates for the next generation of quantum optical experiments with free electrons \cite{di_giulio_free-electron_2020, di_giulio_optical-cavity_2022}.

By definition, any pure Gaussian state $\ket{\psi_\text{G}}$ can be generated from the vacuum $\ket{0}$ by the application of stellar-rank-preserving operations called Gaussian unitaries: $\ket{\psi_\text{G}}=\hat{U}_\text{G} \ket{0}$. The latter can always be decomposed into a series of displacement $\hat{\mathcal{D}}(\alpha)=\exp(\alpha \hat{a}^\dagger- \alpha^* \hat{a})$, squeezing $\hat{\mathcal{S}}(\zeta)=\exp((\zeta (\hat{a}^\dagger)^2- \zeta^* \hat{a}^2)/2)$, and rotation $\hat{\mathcal{R}}(\theta)=\exp(-i\theta \hat{n})$ operations \cite{hahn_assessing_2026}, with $\alpha,\zeta\in\mathbb{C}$ and $\theta \in \mathbb{R}$. We will therefore restrict our study to the interaction between a free electron and three elementary Gaussian states: the vacuum $\ket{0}$, the coherent state $\ket{\alpha}=\hat{\mathcal{D}}(\alpha)\ket{0}$, and the squeezed vacuum (SV) state $\ket{\zeta}=\hat{\mathcal{S}}(\zeta)\ket{0}$. A generalization to any Gaussian state is straightforward from these cases. We will conclude by detailing how our results can in fact be readily applied to a large variety of non-Gaussian states of arbitrary stellar ranks $r^\star \geq 1$.\\ 

All the simulations shown in this paper have been done with a home-built python toolbox \texttt{PyIELS} - based on the \texttt{QuTIP} library \cite{johansson_qutip_2012} -, which can be downloaded on \href{https://github.com/HuLoMa/pyIELS}{Github}.

\begin{figure}
    \centering
    \includegraphics[width=0.8\columnwidth]{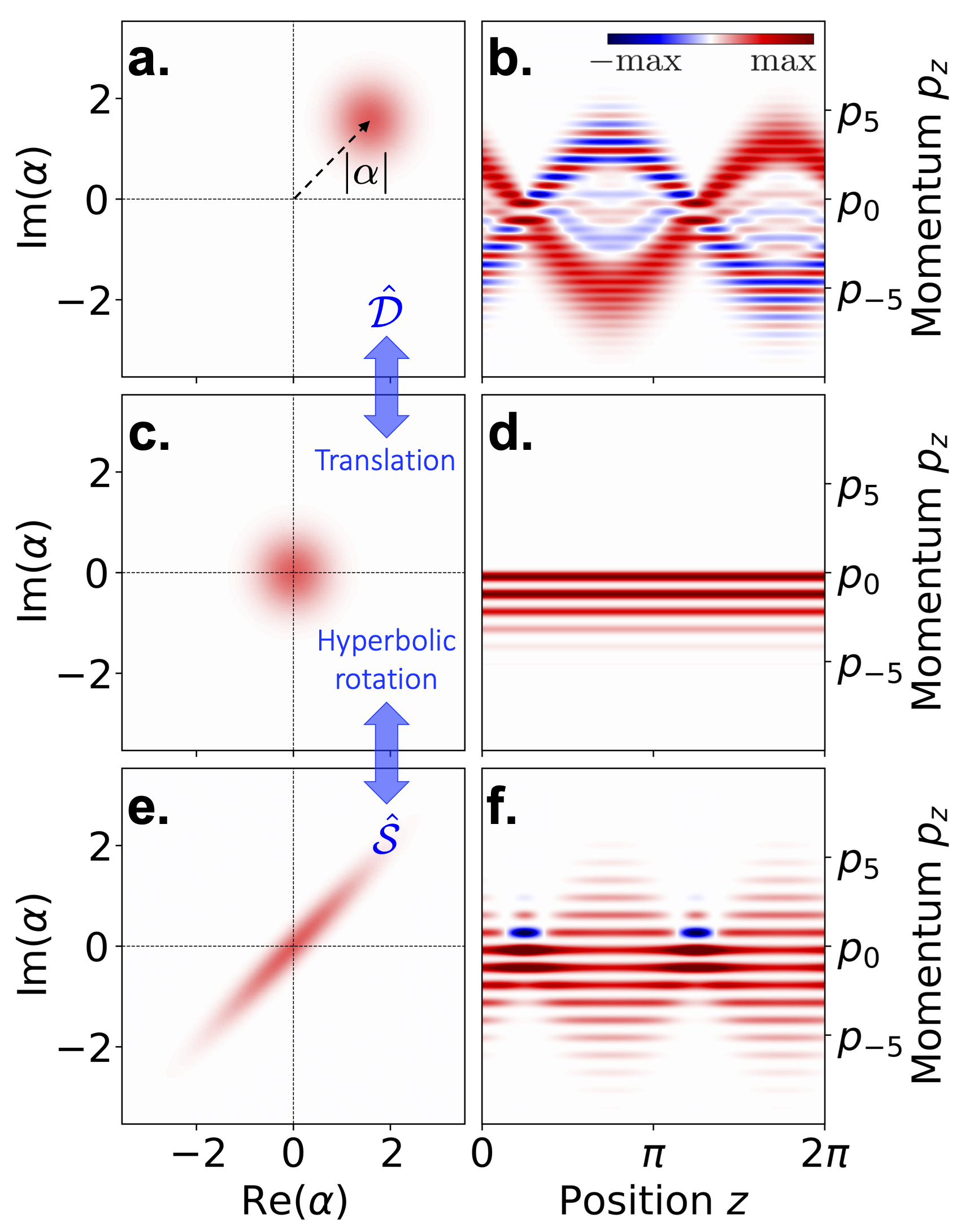}
    \caption{Initial photonic Wigner function of \textbf{(a)} a coherent state $\ket{\alpha}$ with $\vert \alpha \vert^2=5$, \textbf{(c)} the vacuum state $\ket{0}$ and \textbf{(e)} a squeezed vacuum state $\ket{\zeta}$ with $\vert\zeta\vert=1.0$ before their interaction with the electron. \textbf{(b-f)} Final electron Wigner function after their scattering ($g_0=1$) with the corresponding photonic state shown on their left.}
   \label{FIG:figure1}
\end{figure}

\section{Spontaneous scattering: effect of the vacuum fluctuations}\label{SEC:spontaneous_emission}

Throughout this paper, we will study the interaction between an electron and three different photonic states: the coherent state, the vacuum, and the squeezed vacuum. 
In each case, the Wigner functions (WF) of the initial photonic state and the final electronic state are represented in Fig.~\ref{FIG:figure1}. 
We thus begin our analysis with the scattering of a free electron on the vacuum state $\ket{\psi_\text{ph}}=\ket{0}$, a process usually called electron energy-loss (EEL) \cite{garciia_de_abajo_multiple_2013,kfir_entanglements_2019,giulio_probing_2019}. The vacuum WF \cite{barnett_methods_2005}, parametrized by the electromagnetic field quadratures $\Im\{\alpha\},\Re\{\alpha\}$, is represented in Fig.~\ref{FIG:figure1}(c). The WF is centered on the phase-space origin and U(1)-invariant, respectively translating the absence of mean-field $\braket{\hat{a}}_\text{ph}=0$ and of anomalous moment $\braket{\Delta \hat{a} \Delta \hat{a}}_\text{ph}=0$. While containing no photons $\braket{\hat{a}^\dagger\hat{a}}_\text{ph}=0$, the vacuum exhibits non-zero quantum fluctuations, as evidenced by the finite width of its WF and quantified by the symmetrized second order moment,
$\frac{1}{2}\braket{\{\Delta\hat{a},\Delta\hat{a}^\dagger\}}_\text{ph}=\frac{1}{2}$. Applying the scattering operator \eqref{EQ:QuantumPINEM_S} to the initial state $\ket{p_0}\otimes\ket{0}$ gives the final electron--photon state \cite{kfir_entanglements_2019}: 
\begin{equation}\label{EQ:EELS_wavefunction}
    \ket{\psi^\text{vac}}=\hat{S}_\text{Q}\ket{p_0,0}=\sum_{n=0}^{+\infty}\mathcal{C}_n^0\ket{p_{-n},n}
\end{equation}

\noindent where $\mathcal{C}_n^0=(e^{-\vert g_0 \vert^2/2})g_0^n/\sqrt{n!}$ are the Poisson coefficients. The dynamics encompassed in \eqref{EQ:EELS_wavefunction} corresponds to a cascade of spontaneous emissions and emission--reabsorption processes, as visualized with a diagrammatic-like representation (see \cite{lourenco-martins_bridging_2021} for an exact diagrammatic treatment):

\begin{align}\label{DIAG:vacuum_state}
    \setlength{\jot}{20pt} % affecting the line spacing in the environment only
     \exact &= \smash{\EELSZero}  + \smash{\EELSZeroTwo} + \,\hdots \\
     \nonumber \\
     &\oplus{} \nonumber \\
     \exactOne &= \smash{\EELSOne}  + \smash{\EELSOneTwo} + \,\hdots \nonumber \\
     \nonumber \\
     &\oplus{} \nonumber \\
     &\;\,\vdots{} \nonumber 
\end{align}

\noindent where the double line represents the exact electron propagator (taking into account renormalization due to emission-reabsorption), while the straight and wavy lines, respectively, represent the free electron and photon propagators at frequency $\omega$. The $\oplus$ indicates that propagators pertaining to processes with different numbers of final photons ($n$ in \eqref{DIAG:vacuum_state}) are summed incoherently. Consequently, the amplitude of the $n^\text{th}$ diagram in the previous sum is $\mathcal{C}_n^0$ and quantifies the probability of spontaneous emission of $n$ photons. The photon emission-reabsorption process appearing in the coherent sums may be arranged arbitrarily up to infinite order, i.e., including multiple photon emission and reabsorption. We note furthermore that the ``free'' photon emission-reabsorption propagators are actually linked via the cavity field state, which remains unchanged in this process and is therefore omitted.\\  

\noindent One can notice that the joint electron-photon state \eqref{EQ:EELS_wavefunction} is already expressed in Schmidt form, thereby revealing the entanglement between the two sub-systems \cite{kfir_entanglements_2019}. From the reduced final electron density matrix $\hat{\rho}^\text{vac}_e = \Tr_\text{ph}[\ket{\psi^\text{vac}}\bra{\psi^\text{vac}}] = \sum_n \vert \mathcal{C}_n^0 \vert^2 \ket{p_{-n}} \bra{p_{-n}}$, we can compute the entanglement entropy $S_\text{ent}=-\Tr[\hat{\rho}^\text{vac}_e\ln \hat{\rho}^\text{vac}_e]$, which increases with the coupling strength $\vert g_0 \vert$ i.e. $S_\text{ent}= - \sum_n \vert \mathcal{C}_n^0 \vert^2 \ln \vert \mathcal{C}_n^0 \vert^2$.

To further characterize the phase information imprinted on the final electron state, we plot in Fig.~\ref{FIG:figure1}(d) the final electronic WF $W^\text{vac}_e$ from $\hat{\rho}^\text{vac}_e$, where the dimensionless coordinate $z=Z\omega/v$ represents the electron position $Z$ along the optical axis rescaled by the characteristic length $v/\omega$, thereby quantifying the optical phase accumulated along its trajectory, while the conjugate variable $p_z$ corresponds to its longitudinal momentum. $W^\text{vac}_e$ displays lines associated with different momentum components $\ket{p_n}$, corresponding to the exchange of $n$ photons. These components arise from the radial spread of the photonic WF, which encodes vacuum fluctuations, and vanish in the classical field approximation when $g\to0$, where the electron remains in $\ket{p_0}$ (see Fig.~1 in supplementary material (SM) section A), thereby highlighting the quantum nature of spontaneous emission \cite{garcia_de_abajo_electron_2008,liebtrau_spontaneous_2021,milonni_radiation_1975,dalibard_vacuum_1982,milonni_why_1984,audretsch_spontaneous_1994}. Furthermore, these WFs are snapshots of the system at a given time $t_0$, evolving with the parameter $t$. More precisely, the photonic WF rotates around the phase-space origin while the electronic WF scrolls along the $z$-axis, both at angular frequency $\omega$. Their respective rotational and translational symmetries therefore signal the absence of time dependence, in agreement with the Wigner-Weisskopf description of spontaneous emission \cite{fedorov_spontaneous_2005}.

This apparent absence of modulation in the reduced electronic WF does not, however, imply an absence of temporal dynamics. Indeed, entanglement hides phase correlations in electron-photon correlations, which are lost in the reduced descriptions upon decoherence. A complete analysis of the full four-dimensional joint WF, detailed in a companion paper \cite{fraysse_revealing_2026}, reveals a Page-Wootters mechanism whereby the electron position $z$ acts as a clock for the cavity dynamics; we invite interested readers to consult that work alongside this one. For the present article, the important point is that the phase information encoded in the electron is lost upon reduction to the electronic state and thus cannot be recovered by applying the Ramsey scheme $\hat{\mathcal{M}}(g_\text{LO})$.\\ 

The previous analysis can be generalized to an arbitrary pure photonic state $\ket{\psi_\text{ph}}=\sum_{N=0}^{+\infty}f_N\ket{N}$, with $f_N\in\mathbb{C}$. Direct application of the scattering operator
\eqref{EQ:QuantumPINEM_S} yields:
\begin{equation}
    \hat{S}_\text{Q}\ket{p_0}\otimes\ket{\psi_\text{ph}} =\sum_{N=0}^{+\infty}\sum_{n=-N}^{+\infty} f_N\mathcal{C}_n^N\ket{p_{-n},n+N},
\end{equation}
where the coefficients $\mathcal{C}_n^N$ are the matrix elements of the displacement operator $\mathcal{C}_n^N=\bra{N+n}\hat{\mathcal{D}}(g_0)\ket{N}$ in the Fock basis and reduce to the Poisson coefficients $\mathcal{C}_n^0$ of \eqref{EQ:EELS_wavefunction} when $N=0$. This connection reflects the displacement-like structure \cite{feist_quantum_2015,kfir_entanglements_2019} of the scattering operators \eqref{EQ:QuantumPINEM_S} and \eqref{EQ:SemiClassicalPINEM_S}. Although this expansion constitutes a general description of the scattering process, the double sum combining contributions from different initial photon-number sectors does not enable a simple cascade interpretation as in the vacuum case \eqref{DIAG:vacuum_state}. As we will see, a change of representation can restore a similarly simple description for the scattering from our second elementary Gaussian state: the coherent state $\ket{\psi_\text{ph}}=\ket{\alpha}$.\\

\section{Vacuum representation: effect of the mean-field} \label{SEC:vacuum_representation}

A coherent state is obtained by displacing the vacuum $\ket{\alpha}=\hat{\mathcal{D}}(\alpha)\ket{0}$ by $\alpha\in\mathbb{C}$ (see Fig.~\ref{FIG:figure1}(a,c)). The new distance $\vert \alpha \vert$ to the origin now provides a non-zero mean field $\braket{\hat{a}}_\text{ph}=\alpha$ while preserving the anomalous moment $\braket{\Delta \hat{a} \Delta \hat{a}}_\text{ph}=0$ and the symmetrically ordered second moment $\frac{1}{2}\braket{\{\Delta\hat{a},\Delta\hat{a}^\dagger\}}_\text{ph}=\frac{1}{2}$ of the vacuum.

This geometrical property illustrates a central feature that we will further exploit: Gaussian unitaries $\hat{U}_\text{G}$ map to affine symplectic transformations in phase space, which in the present case corresponds to a translation of the vacuum WF by a complex number $\alpha$. Alternatively, one can also use these transformations to change the phase-space coordinate system in order to map the initial scattering on a complex photonic state (e.g., $\ket{\alpha}$ or $\ket{\zeta}$) onto a simpler initial state (e.g., $\ket{0}$), with the different operators expressed in the new basis. This strategy is usually called a change of representation (or picture). The most familiar examples of representations are the dynamical pictures, such as the interaction picture which consists in working in a rotating coordinate system, thus removing the trivial time dependence of the free Hamiltonian from the scattering problem $\hat{\mathcal{S}}^{\text{I}} = \hat{\mathcal{R}}^\dagger(\omega t)\hat{\mathcal{S}}\hat{\mathcal{R}}(\omega t)$.\\

\begin{figure*}
    \centering
    \includegraphics[width=1.0\textwidth]{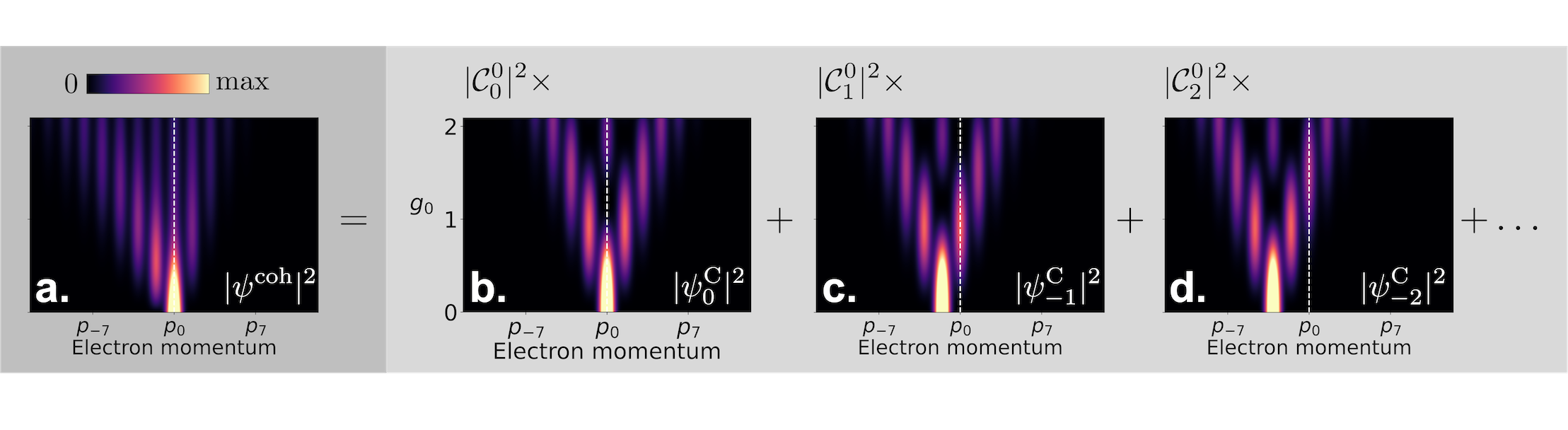}
    \caption{The electron spectrogram $\braket{p \vert \hat{\rho}^e(g_0) \vert p}$ of an electron having interacted with \textbf{(a)} a coherent state with $\overline{n}=|\alpha|^2 =1$ can be decomposed as a sum of a \textbf{(b)} a semi-classical Floquet spectrogram, \textbf{(c)} a 1-photon shifted semi-classical Floquet spectrogram, \textbf{(d)} a 2-photon shifted semi-classical Floquet spectrogram, etc, weighted by the coefficients $\mathcal{C}_n^0$. This property is a consequence of equation \eqref{DIAG:coherent_state}.}
   \label{FIG:figure2}
\end{figure*}

To treat the coherent state, we employ the vacuum representation \cite{barnett_single-photon_2022,barnett_vacuum_2023}, corresponding to a translation of phase-space by $\alpha$, defined by $\hat{O}^{(\alpha)}=\hat{\mathcal{D}}^\dagger(\alpha)\hat{O}\hat{\mathcal{D}}(\alpha)$, where $\hat{O}$ denotes an operator in the original coordinate system (here, the interaction representation), and $\hat{O}^{(\alpha)}$ is the corresponding operator in the shifted phase-space frame. The effect of this transformation can be understood intuitively from the fact that the center-of-mass of the coherent state WF follows a classical trajectory in phase-space \cite{carruthers_coherent_1965,bengtsson_geometry_2017}, governed by Hamilton's equations of motion for a classical harmonic oscillator. The vacuum representation thus consists in expressing the states in a reference frame centered on this classical trajectory, thereby mapping the coherent state $\ket{\alpha}$ onto the vacuum state $\ket{0}_{(\alpha)}$ (see Fig.~\ref{FIG:figure1}(a,c)). Equivalently, it introduces a classical offset in the electric-field operator $\hat{\vec{E}}=\mathcal{E}_0\hat{a}+\mathcal{E}_0^*\hat{a}^\dagger$ ($\mathcal{E}_0$ is the complex field envelope) \cite{barnett_single-photon_2022}:
\begin{equation}
\label{EQ:vacuum_picture_E_operator}
\hat{\vec{E}}^{(\alpha)}=\hat{\vec{E}}+\underbrace{\left[\mathcal{E}_0(\vec{r})\alpha+\mathcal{E}_0^*(\vec{r})\alpha^*\right]}_{=\vec{E}_\text{C}},
\end{equation}

\noindent With this new tool in hand, let us resume computing the free-electron scattering on a coherent state $\ket{\psi^\text{coh}}=\hat{S}_\text{Q}\ket{p_0}\otimes\ket{\alpha}$. Elegantly, in the vacuum picture it takes the form of a spontaneous interaction, i.e., $\ket{\psi^\text{coh}}_{(\alpha)}=\hat{S}^{(\alpha)}_\text{Q}\ket{p_0}\otimes\ket{0}_{(\alpha)}$, with (see SM section B for a detailed derivation): 
 \begin{equation}
    \hat{S}^{(\alpha)}_Q=\hat{\mathcal{D}}^\dagger(\alpha)\hat{S}_Q\hat{\mathcal{D}}(\alpha)=\hat{S}_C\hat{S}_Q
    \end{equation}
\noindent where $\hat{S}_C$ is defined in \eqref{EQ:SemiClassicalPINEM_S} with $g=-\alpha g_0^*$. 
We emphasize the fact that this change of reference frame affects only the photonic phase-space and leaves the electron phase-space unchanged.
Indeed, in the new reference frame, the classical trajectory component has been transferred from the state $\ket{\alpha} \to \ket{0}$ to the operator $\hat{S}_Q \to \hat{S}_C\hat{S}_Q$. This result can be understood from \eqref{EQ:vacuum_picture_E_operator} as the S-matrix being essentially an exponential of the electric field operator, the classical electric field offset maps into an additional classical prefactor $\hat{S}_C$. Harvesting our previous efforts for the spontaneous scattering case \eqref{EQ:EELS_wavefunction}, the calculations in the vacuum picture become trivial (see SM section C):
\begin{eqnarray}
    \ket{\psi^\text{coh}}_{(\alpha)}&=&\hat{S}^{(\alpha)}_Q \ket{p_0,0}_{(\alpha)}\\
    &=& \hat{S}_\text{C} \ket{\psi^\text{vac}}_{(\alpha)}\\
    &=& \sum_{n\in\mathbb{N}}\mathcal{C}_n^0 \ket{\psi^\text{C}_{-n}}\otimes \ket{n}_{(\alpha)} \label{EQ:vacuum_picture_final_state}
\end{eqnarray} 

\noindent where we have defined:
\begin{equation}\label{EQ:Floquet_states}
    \ket{\psi^\text{C}_{-n}} = \hat{S}_C \ket{p_{-n}} = \sum_{k\in\mathbb{Z}} c_{k} \ket{p_{k-n}}
\end{equation}

 \noindent which corresponds to generalized coherent states of the E(2) group \cite{guerrero_coherent_2025}. Physically, they correspond to the previously introduced Floquet states - i.e., superpositions of momentum states $\ket{p_n}$ resulting from Rabi oscillations triggered by a classical field \cite{feist_quantum_2015} - shifted by $n$ photons to the loss side (see Fig.~\ref{FIG:figure2}(c,d)). Therefore, in the vacuum picture, the free-electron interaction with a coherent state \eqref{EQ:vacuum_picture_final_state} admits the simple diagrammatic representation:

\begin{align}\label{DIAG:coherent_state}
    \setlength{\jot}{20pt} % affecting the line spacing in the environment only
     \exact &= \smash{\PINEMZero}  + \smash{\PINEMZeroTwo} + \,\hdots \\
     \nonumber \\
     &\oplus{} \nonumber \\
     \exactOne &= \smash{\PINEMOne}  + \smash{\PINEMOneTwo} + \,\hdots \nonumber \\
     \nonumber \\
     &\oplus{} \nonumber \\
     &\;\,\vdots{} \nonumber
\end{align}

\noindent which is a cascade of spontaneous emissions of photons (as in \eqref{DIAG:vacuum_state}) but now attached to Floquet-like modulations of the electron propagator represented by wavy lines. Each of these processes can be unambiguously attributed to one of the two moments of the initial coherent state: the symmetrically ordered second moment $\frac{1}{2}\braket{\{\Delta\hat{a},\Delta\hat{a}^\dagger\}}_\text{ph}=\frac{1}{2}$ is responsible for spontaneous photon emissions, while the mean field $\braket{\hat{a}}_\text{ph}=\alpha$ accounts for the classical component of the dynamics that gives rise to the Floquet modulations. This expansion thus provides a natural formulation of the classical limit, in which only the first diagram contributes significantly. 

In a nutshell, thanks to the vacuum picture, we have successfully isolated the contributions of each moment of the Gaussian state, thereby addressing the main question of this letter. This key result is illustrated in Fig.~\ref{FIG:figure2}, where the final electron spectrogram after interaction with a coherent state \cite{giulio_probing_2019} can be decomposed as a sum of elementary Floquet-like spectrograms, typically observed in photon-induced near-field electron microscopy (PINEM) experiments \cite{feist_quantum_2015}. 
In other words, this interaction can be viewed as an unordered sequence of spontaneous emissions and classical modulations.
This is quantified by the following equation: 
\begin{equation}
    P_k =  \braket{p_k \vert \hat{\rho}^e \vert p_k}=e^{-|g_0|^2}\sum_{n\in\mathbb{N}}\left|\frac{g_0^n}{\sqrt{n!}}J_{n+k}\left(2|g|\right)\right|^2
\end{equation}

\noindent which provides a new and simple interpretation for the final electron momentum populations.\\

We conclude this section by exploring the consequences of this decomposition for the Ramsey scheme $\hat{\mathcal{M}}(g_\text{LO})$. We begin by restoring the initial interaction picture by returning to the original phase-space coordinate in which the final state reads (see SM section C): 
\begin{equation}\label{EQ:IELS_coherent_state_DNSbasis}
    \ket{\psi^\text{coh}}=\sum_{n=0}^{+\infty}\mathcal{C}_n^0\ket{\psi^\text{C}_{-n}}\otimes\ket{\alpha,n}
\end{equation}

\noindent where the so-called displaced number states (DNS) $\ket{\alpha,n}=\hat{\mathcal{D}}(\alpha)\ket{n}$ form an orthonormal basis \cite{de_oliveira_properties_1990}. Moreover, since $\hat{S}_\text{C}$ is unitary and invertible, $\{ \psi^\text{C}_{-n} \}_{n}$ also form a basis of the electron Hilbert space. Consequently, \eqref{EQ:IELS_coherent_state_DNSbasis} constitutes a Schmidt decomposition highlighting the electron-photon entanglement in the Floquet-DNS basis. However, none of these basis constitute a measurement basis on which a post-selection is possible, thereby preventing any straightforward entanglement-based protocols. However, the Ramsey operator $\hat{\mathcal{M}}(g_\text{LO})$ adds a Floquet-like modulation to the electron component, as shown on Fig.~\ref{Fig:figure3}(a). In particular, when the LO and the coherent state are perfectly out-of-phase $\phi=\pi$, the mean-field contribution of the coherent state is perfectly cancelled (see Fig.~\ref{Fig:figure3}(c)) leaving the electron-photon state in the form (see SM section D):
\begin{equation}
    \hat{\mathcal{M}}(g_\text{LO})\ket{\psi^\text{coh}}=\sum_{n=0}^{+\infty}\mathcal{C}_n^0\ket{p_{-n}}\otimes\ket{\alpha,n}
\end{equation}

\noindent which is equivalent to \eqref{EQ:EELS_wavefunction} but with the DNS basis replacing the Fock basis. Post-selection of the electron in any momentum component $\ket{p_{-n}}$, readily accessible in an electron microscope using a spectrometer and an event-based detector \cite{feist_cavity-mediated_2022,arend_electrons_2025}, thus enables the heralded generation of DNS of stellar rank $r^\star(\ket{\alpha,n})$ through a simple two-stages interaction protocol \cite{ben_hayun_shaping_2021}.

\section{Squeeze representation: effect of the anomalous moment} \label{SEC:squeeze_representation}

We finally turn to our last elementary Gaussian state - the squeezed vacuum state $\ket{\psi_\text{ph}}=\ket{\zeta}$ with $\zeta = re^{i\theta}$ in polar form - which is obtained via an hyperbolic rotation of the vacuum $\ket{\zeta}=\hat{\mathcal{S}}(\zeta) \ket{0}$. This operation stretches the WF along one quadrature by a factor $e^r$, while contracting it along the conjugate quadrature by a factor $e^{-r}$, preserving phase-space area and leading to an ellipsoidal phase-space density, see Fig.~\ref{FIG:figure1}(e). Therefore, while still having no mean field $\braket{\hat{a}}_\text{ph}=0$, the asymmetry of its phase-space fluctuations gives rise to an anomalous moment $\braket{\hat{a}^2}_\text{ph}=-\frac{1}{2}e^{i\theta} \text{sinh}(2r)$.\\

We can apply the same strategy as in the coherent state case and change representation to map the squeezed vacuum to a vacuum state $\ket{\zeta} \to \ket{0}$. This is done by adopting the so-called squeeze picture $\hat{O}^{(\zeta)}=\hat{\mathcal{S}}^\dagger(\zeta)\hat{O}\hat{\mathcal{S}}(\zeta)$ \cite{barnett_methods_2005} which performs an hyperbolic rotation of the phase-space coordinates. In this new coordinate system, the electron-photon scattering matrix \eqref{EQ:QuantumPINEM_S} factorizes as (see SM section E):
\begin{equation}\label{EQ:S-matrix_squeeze_picture}
    \begin{split}        
        \hat{S}_Q^{(\zeta)}=\underbrace{\text{exp}\left(g\hat{b}^{\dagger2}-g^*\hat{b}^{2}\right)}_{\hat{S}_\text{C}^{2\omega}} &\underbrace{\text{exp}\left(\nu_0\hat{b}^\dagger\hat{a}^\dagger-\nu_0^*\hat{b}\hat{a}\right)}_{\hat{S}_\text{CR}}\\
        &\times\underbrace{\text{exp}\left( \delta_0\hat{b}\hat{a}^\dagger- \delta_0^*\hat{b}^\dagger\hat{a}\right)}_{\hat{S}_\text{Q}}
    \end{split}
\end{equation}

\noindent where we have defined the effective coupling amplitudes $g=\frac{\vert g_0 \vert^2}{2} \braket{\hat{a}^2}$, $\delta_0=g_0\text{cosh}(r)$, $\nu_0=g_0^*e^{i\theta}\text{sinh}(r)$. Remarkably, the first S-matrix $\hat{S}_\text{C}^{2\omega}$ is simply the classical Floquet S-matrix but at a different frequency $2\omega$ and with a coupling amplitude proportional to the anomalous moment $\braket{\hat{a}^2}$. This can be understood by looking at the squeezed vacuum WF (see Fig.~\ref{FIG:figure1}(e)), which displays a clear C$_2$ symmetry, meaning that it oscillates twice as fast as the field, i.e., at $2\omega$. The second S-matrix $\hat{S}_\text{CR}$ represents the so-called counter-rotating scattering, involving energy-nonconserving terms such as $\hat{a}\hat{b}$ or $\hat{a}^\dagger\hat{b}^\dagger$ \cite{stefano_feynman-diagrams_2017}. Finally, the third S-matrix $\hat{S}_\text{Q}$ corresponds to the standard electron-photon interaction \eqref{EQ:QuantumPINEM_S}. The appearance of the counter-rotating terms and the effective coupling amplitudes $\nu_0$ and $\delta_0$ is a key result, as it shows the potential of free electrons as analogue quantum simulators of strongly coupled dynamics. Such a parametric amplification of light-matter interaction has recently been demonstrated in atom-cavity coupling and used to reach ultra- to deep-strong coupling regimes \cite{qin_exponentially_2018,leroux_enhancing_2018,villiers_dynamically_2024}. With equation \eqref{EQ:S-matrix_squeeze_picture} now in hand, we can compute the final electron-photon state and map it back to the initial interaction picture (see SM section F):
\begin{equation}\label{EQ:IELS_SV_SNSbasis}
        \ket{\psi^{\text{SV}}}=\sum_{n=0}^{+\infty}\sum_{k=0}^{+\infty}\mathcal{C}_n^0\mathcal{C}_{k-n}^n\ket{\psi^{2\omega,C}_{k-2n}}\otimes\ket{\zeta,k}
\end{equation}    

\noindent where the electron states $\ket{\psi^{2\omega,C}_{k-2n}}$ correspond to the Floquet modulated states \eqref{EQ:Floquet_states} at frequency $2\omega$, while the photonic states $\ket{\zeta,k}=\hat{\mathcal{S}}(\zeta)\ket{k}$ are the squeezed number state (SNS) \cite{kim_properties_1989,moller_displaced_1996}. Thus, we successfully identified that the anomalous moment $\braket{\hat{a}^2}$ indeed leads to a $2\omega$ modulation of the electron wavefunction, as evidenced by the electron WF $W^\text{SV}_e$ in Fig.~\ref{FIG:figure1}(f). Its effect, however, is not limited to this, as the additional counter-rotating interaction prevents the state in Eq.~\eqref{EQ:IELS_SV_SNSbasis} from taking an explicit Schmidt form.\\

\begin{figure}  
    \centering
    \includegraphics[width=1.0\columnwidth]{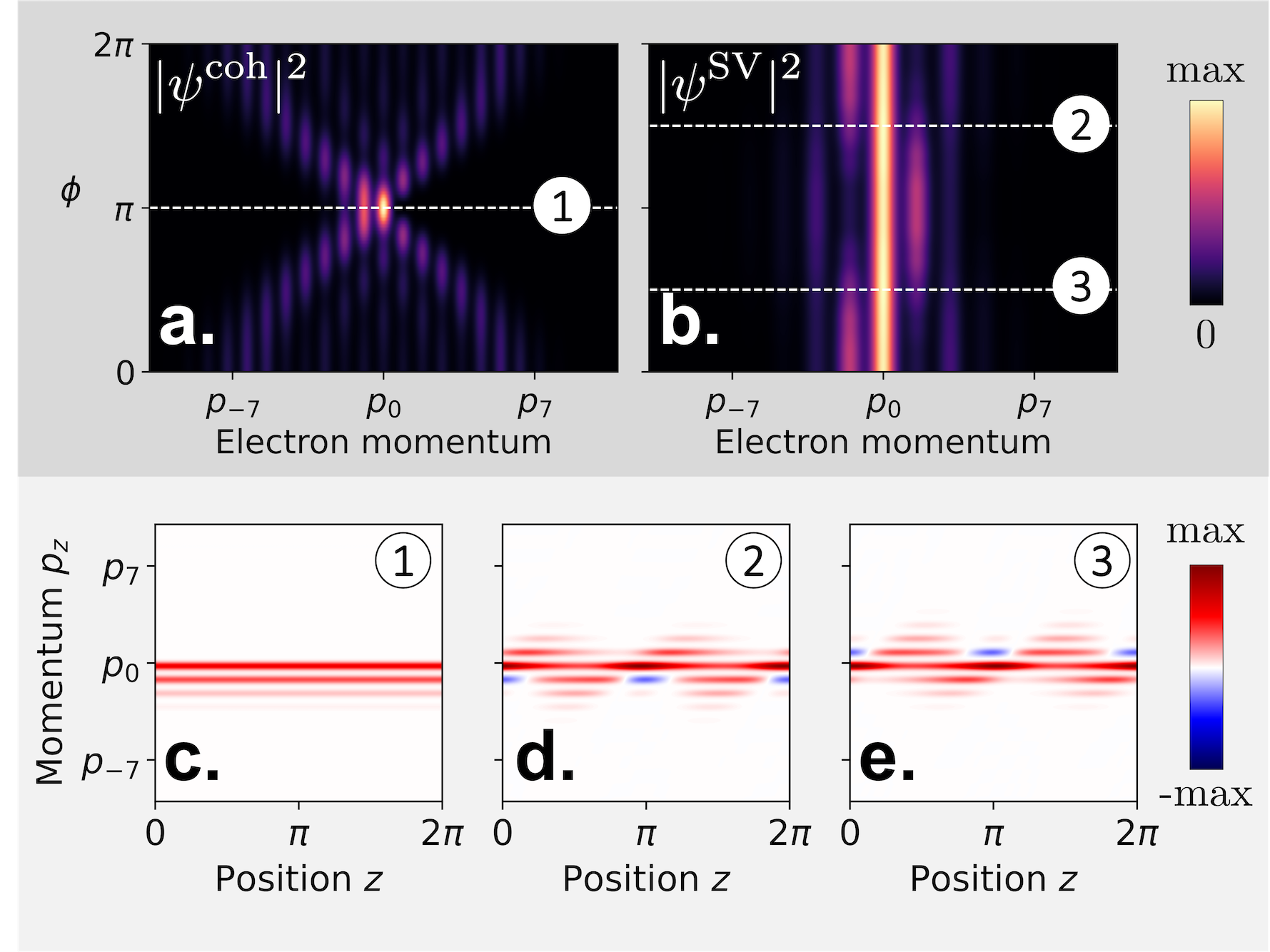}
    \caption{Ramsey spectrograms showing the electron momentum populations as a function of the phase difference $\phi$ between the LO and the initial \textbf{(a)} coherent and \textbf{(b)} squeezed vacuum (SV) states - both with a mean number $\overline{n}=2$ of photons. The coupling amplitude between the electron and these states is set to $\vert g_0\vert=0.5$, the amplitude of the LO is $\vert g_\text{LO} \vert= \sqrt{\overline{n}}\vert g_0\vert$ and its frequency is set to $\omega$ in (a) and $2\omega$ in (b). \textbf{(c-d)} Final electron WFs after the Ramsey gate when the phase $\phi$ is chosen at the position (1-3) on pannels (a) and (b).}
   \label{Fig:figure3}
\end{figure}

The Ramsey scheme $\hat{\mathcal{M}}(g_\text{LO})$ is suited to further evidence the non-trivial consequences of the counter-rotating terms. First, the final electron WF is plotted in Fig.~\ref{Fig:figure3}(d,e) for $\phi = \pi/2$ and $3\pi/2$, respectively, showing that a phase difference of $\pi$ in the LO simply mirrors the WF along the momentum axis. Furthermore, setting the frequency of the LO and scanning the relative phase $\phi$ does not enable one to cancel the $2\omega$ modulation of the electron wavefunction, see Fig.~\ref{Fig:figure3}(b).

To understand the physical mechanism at play here, let us recall that we have shown that the first interaction can be written as $\hat{S}_C^{2\omega}\hat{S}_\text{CR}\hat{S}_Q\ket{p_0,0}_{(\zeta)}$. For $\phi = \pi$ the LO then applies $(\hat{S}_C^{2\omega})^\dagger \otimes\text{Id}_\text{ph}$, thereby leaving the final state in the form $\ket{\psi_f}=\hat{S}_\text{CR}\hat{S}_Q\ket{p_0,0}_{(\zeta)}$, therefore one might think that classical modulation has been suppressed. However, one can also show the non-trivial commutation relation:
\begin{equation}\label{EQ:commutation_CR_Q}
    \hat{S}_\text{C}^{2\omega} \hat{S}_\text{CR} \hat{S}_\text{Q}=(\hat{S}_\text{C}^{2\omega})^\dagger\hat{S}_\text{Q} \hat{S}_\text{CR}
\end{equation}

\noindent meaning that the final states also reads $\ket{\psi_f}=((\hat{S}_C^{2\omega})^\dagger)^2\hat{S}_Q\hat{S}_\text{CR}\ket{p_0,0}_{(\zeta)}$ where the $2\omega$-modulation is still visible. The inability to demodulate this $2\omega$ modulation highlights its fundamentally non-classical origin, as it arises from oscillations of the field fluctuations $\braket{\hat{E}^2}$ rather than of the field itself $\braket{\hat{E}}$, as is the case for classical modulations.

\section{Conclusion}

\begin{figure}
    \centering
    \includegraphics[width=0.8\columnwidth]{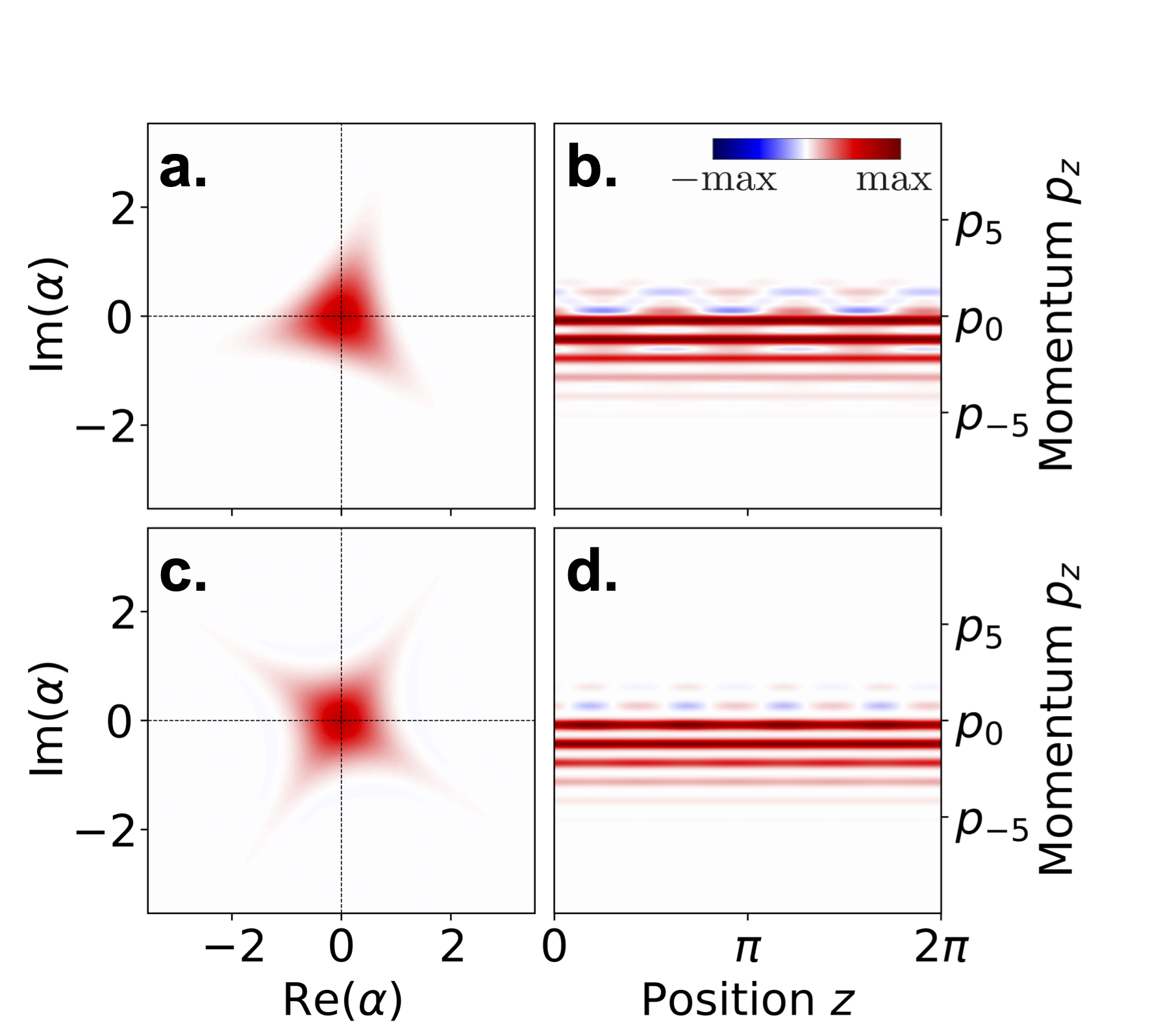}
    \caption{Initial photonic WF of \textbf{(a)} a tri-squeezed ($r=0.2$) and \textbf{(c)} a quad-squeezed vacuum ($r=0.1$) states before their interaction with the electron. \textbf{(b,d)} Final electron WF after their scattering ($g_0=1$) with the corresponding photonic state shown on their left.}
   \label{Fig:figure4}
\end{figure}

In this article, we have successfully identified the role of the symmetrized second order moment $\frac{1}{2}\braket{\{\Delta\hat{a},\Delta\hat{a}^\dagger\}}_\text{ph}$, the mean-field $\braket{\hat{a}}_\text{ph}$, and the anomalous moment $\braket{\Delta \hat{a} \Delta \hat{a}}_\text{ph}$, responsible for spontaneous emissions (see section \ref{SEC:spontaneous_emission}), classical (Floquet-like) modulations (section \ref{SEC:vacuum_representation}), and non-classical modulations at $2\omega$ (section \ref{SEC:squeeze_representation}), respectively.
These results can be generalized to any Gaussian state $\ket{\psi_\text{G}}=\hat{U}_\text{G} \ket{0}$ by decomposing the Gaussian unitaries as a sequence of displacement and squeezing operations, thus enabling the state to be mapped to the vacuum $\ket{\psi_\text{G}} \to \ket{0}$ through an appropriate symplectic transformation of phase-space. However, these results are not limited to Gaussian states and can also be applied to a large variety of non-Gaussian states.\\

First, our results directly apply to any number state and DNS $\ket{\alpha,N}$ of higher stellar rank $r^\star(\ket{\alpha,N})=N$. Indeed, the free-electron scattering on a number state $\ket{N}$ gives the following final state (SM section G and \cite{kfir_entanglements_2019,giulio_probing_2019}):
\begin{eqnarray}\label{EQ:NBR_state_wavefunction}
    \ket{\psi^\text{NBR}} = \sum_{n=-N}^{+\infty}\mathcal{C}_n^N\ket{p_{-n},N+n}
\end{eqnarray}

\noindent where the superscript NBR stands for ``number state''. 
This state is remarkably similar to the vacuum case \eqref{EQ:EELS_wavefunction}, as it can be evidenced from its diagramatic representation:

\begin{align}\label{DIAG:NBR_state}
    \setlength{\jot}{20pt}
     &\;\,\vdots{} \nonumber \\
     \exactMinOne &= \smash{\EELSMinOne}  + \smash{\EELSMinOneTwo} + \,\hdots \nonumber \\\nonumber \\
     &\oplus{} \nonumber \\
     \nonumber \\
     \exact &= \smash{\EELSZero}  + \smash{\EELSZeroTwo} + \,\hdots \\
     \nonumber \\
     &\oplus{} \nonumber \\
     \exactOne &= \smash{\EELSOne}  + \smash{\EELSOneTwo} + \,\hdots \nonumber \\
     \nonumber \\
     &\oplus{} \nonumber \\
     &\;\,\vdots{} \nonumber 
\end{align}
%\vspace{2ex}

\noindent which is almost equivalent to \eqref{DIAG:vacuum_state}, except for implicitly different amplitudes of the propagators with the same number of external photon lines due to a different photon field state and the incoherent sum extending towards the possible absorption of up to $N$ photon lines. The presence of these lines is the signature of a stimulated process, as already evidenced in \cite{garcia_de_abajo_electron_2008,asenjo-garcia_plasmon_2013}. Nevertheless, the final electron WF after interaction with a number state exhibits no modulation (see Fig.~2 in SM section G) and is therefore similar to the vacuum case (Fig.~\ref{FIG:figure1}(d)), except for the presence of positive momentum components. It is therefore clear that the spontaneous/stimulated character of the scattering process plays a role in the physics of phase modulation: the maximal phase uncertainty \cite{carruthers_coherent_1965-1,mendas_number-phase_1994,opatrny_number-phase_1995,matia-hernando_nonclassicality_2011} is solely responsible for the absence of time dependence in the final electron WF. DNS can then be treated via the vacuum representation and give (see SM section C):
\begin{equation}
    \ket{\psi^\text{DNS}}=\sum_{n=-N}^{+\infty}\mathcal{C}_n^N\ket{\psi^\text{C}_{-n}}\otimes\ket{\alpha,N+n}
\end{equation}

\noindent which, as for the coherent state, is a cascade of spontaneous emissions (quantum contribution) and Floquet modulations (classical contribution), with the additional possibility of absorbing up to $N$ photon lines:

\begin{align}
    \setlength{\jot}{20pt} 
     &\;\,\vdots{} \nonumber \\
     \exactMinOne &= \smash{\PINEMMinOne}  + \smash{\PINEMMinOneTwo} + \,\hdots \nonumber \\\nonumber \\
     &\oplus{} \nonumber \\
     \nonumber \\
     \exact &= \smash{\PINEMZero}  + \smash{\PINEMZeroTwo} + \,\hdots \\
     \nonumber \\
     &\oplus{} \nonumber \\
     \exactOne &= \smash{\PINEMOne}  + \smash{\PINEMOneTwo} + \,\hdots \nonumber \\
     \nonumber \\
     &\oplus{} \nonumber \\
     &\;\,\vdots{} \nonumber
     \label{DIAG:DNS_state}
\end{align}
\vspace{2ex}

Finally, generalized squeezed vacuum states $\ket{\kappa_n}=\hat{\mathcal{S}}_n(\kappa) \ket{0}$, generated by non-quadratic Hamiltonians $\hat{\mathcal{S}}_n(\kappa) = e^{(\kappa\hat{a}^{\dagger n}-\kappa^*\hat{a}^n)/n}$ \cite{braunstein_generalized_1987,bazavan_squeezing_2026}, can be treated analogously to the squeezed vacuum case. The first non-zero moment of the state $\ket{\kappa_n}$ is the $n^\text{th}$-order coherence $\braket{\hat{a}^n}$, which transforms under rotation as $\braket{\hat{a}^m} \xrightarrow{\hat{U}(\phi)} e^{-i m \phi}\braket{\hat{a}^m}$ (see SM section H). The WF of these states therefore presents a C$_n$ symmetry (see Fig.~\ref{Fig:figure4}(a,c)) and imprints a non-classical $n\omega$ modulation on the electron wavefunction (Fig.~\ref{Fig:figure4}(b,d)).

%% ======================================================
\PRLsep

\begin{acknowledgments}
This study has been supported through the grant NanoX n° ANR-17-EURE-0009 in the framework of the "Programme des Investissements d’Avenir" and by the European Union under grant agreement no. 101094299 (IMPRESS). This work was partly funded by the European Union (ERC Advanced Grant FreeQCC, Grant Agreement No. 101201156).
\end{acknowledgments}

\bibliographystyle{unsrt}
\bibliography{Quantum_Ramsey.bib}

\newpage
\appendix
\onecolumngrid
\begin{center}
    \sffamily\Large\bfseries Supplementary Material
\end{center}

\section{Classical vs Quantum models}\label{APP:classical_vs_quantum}

\begin{figure}[h!]
    \centering
    \includegraphics[width=0.6\columnwidth]{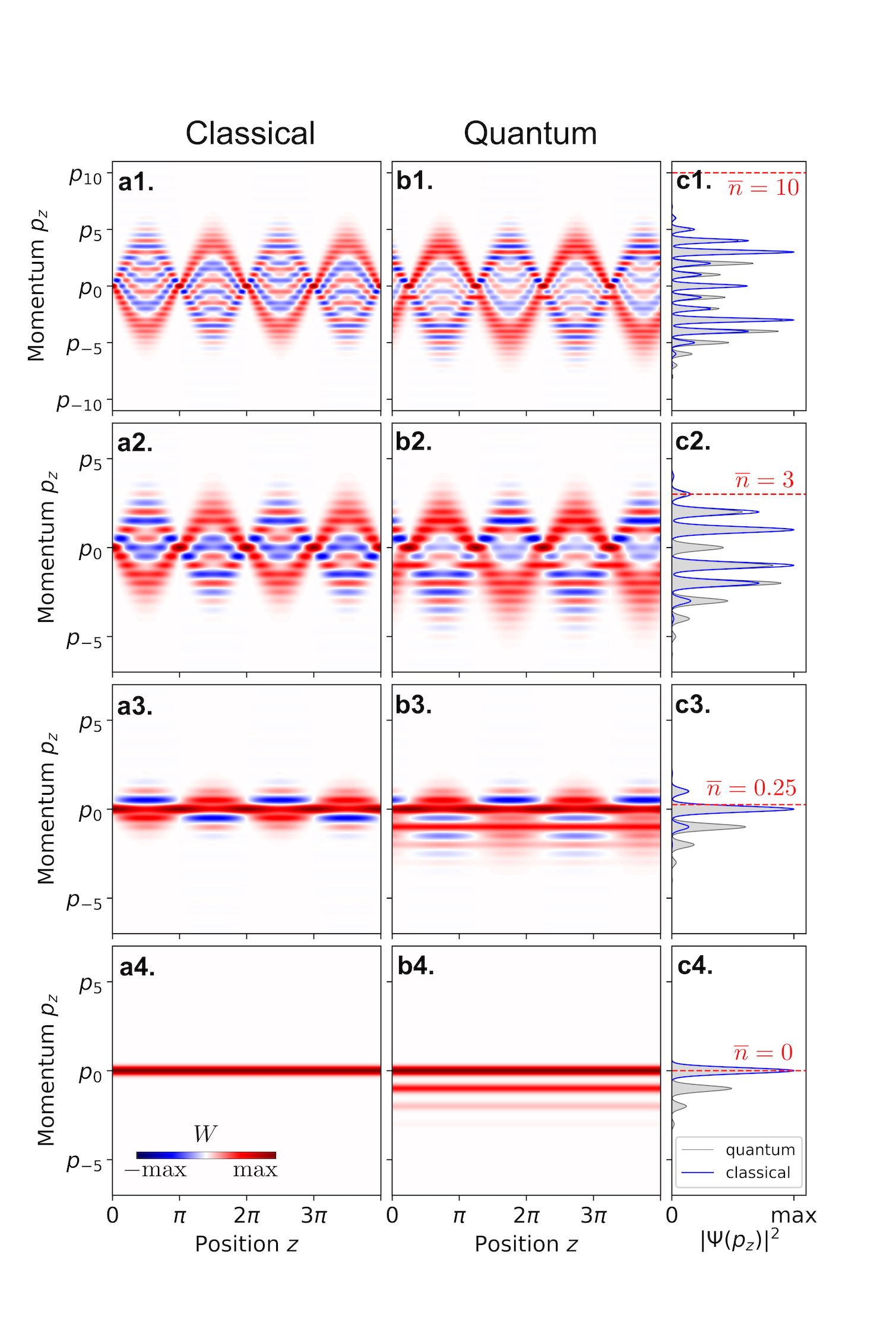}
    \caption{\textbf{Comparison between the classical and quantum electron Wigner function after interaction with a (quasi-)classical state with varying $\overline{n}$}. \textbf{a1.-a.4} Electron WF after their interaction with a classical field represented by the Floquet operator $\hat{S}_\text{C}$ where the coupling amplitude is set to $g=g_0*\sqrt{\overline{n}}$ with $g_0=0.7$ and $\overline{n}=10$, $3$, $0.25$ and $0$ respectively. \textbf{b1.-b.4} Electron WF after their interaction with a coherent state represented by the scattering operator $\hat{S}_\text{Q}$ with $g_0=0.7$ and $\overline{n}=10$, $3$, $0.25$ and $0$ respectively. \textbf{c1.-c.4} Integral of the previous WF over the position coordinate $z$ representing the momentum spectra of the electron state. \textbf{a1.} corresponds to the standard semi-classical photon-induced near-field electron microscopy theory \cite{feist_quantum_2015} while \textbf{b4.} matches the quantum theory of electron-energy loss spectroscopy \cite{garcia_de_abajo_optical_2010}.}
   \label{Fig:figure1_app}
\end{figure}

\section{Vacuum picture of the S-matrix} \label{APP:vacuum_picture_S-matrix}

\noindent We define the vacuum picture of an operator $\hat{O}$ by:
\begin{equation}
    \hat{O}^{(\alpha)} = \hat{\mathcal{D}}^\dagger(\alpha)\hat{O}\hat{\mathcal{D}}(\alpha)
\end{equation}
And for a photonic state $\ket{\psi}$:
\begin{equation}
    \ket{\psi}_{(\alpha)}=\hat{\mathcal{D}}^\dagger(\alpha)\ket{\psi}
\end{equation}
Then, we want to compute de vacuum picture of the scattering matrix, which is given by :
\begin{equation}
    \hat{S}_Q^{(\alpha)}=\hat{\mathcal{D}}^\dagger(\alpha)\hat{S}_Q\hat{\mathcal{D}}(\alpha)
\end{equation}
In order to do the calculation, we can use the fact that $\hat{S}_Q=\hat{\mathcal{D}}(g_0\hat{b})$, and the following property of the displacement operator:
\begin{equation}
    \hat{\mathcal{D}}(\alpha)\hat{\mathcal{D}}(\beta)=e^{\alpha\beta^*-\alpha^*\beta}\hat{\mathcal{D}}(\beta)\hat{\mathcal{D}}(\alpha)
\end{equation}
Then :
\begin{equation}\label{eq:commutation S and D}
    \hat{S}_\text{Q}\hat{\mathcal{D}}(\alpha) = \underbrace{\textcolor{black}{e^{\alpha^*g_0\hat{b}-\alpha g_0^*\hat{b}^\dagger}}}_{=\textcolor{black}{\hat{S}_C}}\hat{\mathcal{D}}(\alpha)\hat{S}_\text{Q}
\end{equation}
Thus the scattering matrix in the vacuum picture is given by :
\begin{equation}
    \hat{S}_Q^{(\alpha)}=\hat{S}_C\hat{S}_Q
\end{equation}
Thus, applying the vacuum picture on the scattering matrix make appear the classical modulation $\hat{S}_C$, with $g=-\alpha g_0^*$.

\section{Free-electron scattering by coherent and displaced number states in the vacuum picture}\label{APP:PINEM_coh_vacuum_picture}

\noindent In vacuum picture, the coherent state is represented by the state $\ket{0}_\alpha$, thus the intial electron photon state is given by $\ket{p_0,0}_{(\alpha)}$.
After interaction, we have:
\begin{equation}
    \ket{\psi^\text{coh}}_{(\alpha)}=\hat{S}_C\hat{S}_Q\ket{p_0,0}_{(\alpha)}=\hat{S}_C\ket{\psi^{\text{vac}}}_{(\alpha)}
\end{equation}
Thus, using the vacuum picture make the EELS state $\ket{\psi^{\text{vac}}}_{(\alpha)}$ appears in the above equation. Then, when we will apply the second scattering matrix $\hat{S}_C$, it will only act on the electronic part of the state. 
Thus, the effective exchange of photon in this picture is only due to spontaneous emissions. We can define the following electronic state :
\begin{equation}
    \ket{\psi_n^C}=\hat{S}_C\ket{p_n}=\sum_{k=-\infty}^{+\infty}c_k\ket{p_{k+n}}
\end{equation}
With $c_k=e^{ik\theta}J_k(2|g|)$, $\theta$ being the argument of $g$.
One can notice that the $\{\ket{\psi^C_n}\}$ constitute a basis of the electron Hilbert space. Therefore, the final electron-photon state in vacuum picture is given by :
\begin{equation}
    \ket{\psi^\text{coh}}_{(\alpha)}=\sum_{n=0}^{+\infty}\mathcal{C}_n^0\ket{\psi^\text{C}_{-n}}\otimes\ket{n}_{(\alpha)}
\end{equation}

\noindent Then if we go back to interaction picture:
\begin{equation}
    \ket{\psi^\text{coh}}=\sum_{n=0}^{+\infty}\mathcal{C}_n^0\ket{\psi^\text{C}_{-n}}\otimes\ket{\alpha,n}
\end{equation}
Thus, in the final state the $\ket{\psi^C_{-n}}$ are entangled to the displaced number states $\ket{\alpha,n}$ 
Then if we take the partial trace along the photonic degree of freedom we get :
\begin{equation}
    \begin{gathered}
        \hat{\rho}^\text{e}=\sum_{n=0}^{+\infty}\bra{\alpha,n}\hat{\rho}\ket{\alpha,n}=\sum_{n=0}^{+\infty}|\mathcal{C}_n^0|^2\ket{\psi^\text{C}_{-n}}\bra{\psi^\text{C}_{-n}}
    \end{gathered}
\end{equation}
Thus the electronic density matrix is diagonal in the $\{\ket{\psi^C_n}\}$ basis.
Then the final spectrum will be a sum of the contributions of all these modulated states. Then, in the momentum state basis:
\begin{equation}
    \hat{\rho}^\text{e}=\sum_{n=0}^{\infty}\sum_{k,k'=-\infty}^{+\infty}|\mathcal{C}_n^0|^2c_{n,k}c_{n,k'}^*\ket{p_{k-n}}\bra{p_{k'-n}}
\end{equation}

\noindent Then we can obtain the probability to measure the momentum $p_k$:
\begin{equation}
    P_k=\bra{p_k}\hat{\rho}^e\ket{p_k}=e^{-|g_0|^2}\sum_{n=0}^{+\infty}\left|\frac{g_0^n}{\sqrt{n!}}J_{n+k}\left(2|g|\right)\right|^2
\end{equation}
Then we can generalized this method for an initial photonic state with the form $\ket{\alpha,N}=\hat{\mathcal{D}}(\alpha)\ket{N}$.
Then, the electron-photon state after interaction with the initial state $\ket{p_0}\otimes\ket{\alpha,N}=\ket{p_0,N}_{(\alpha)}$ is given by :
\begin{equation}
    \ket{\psi^\text{DNS}}_{(\alpha)}=\hat{S}_C\hat{S}_Q\ket{p_0,N}_{(\alpha)}=\hat{S}_C\ket{\psi^{\text{NBR}}}_{(\alpha)}
\end{equation}
Then we apply the classical modulation matrix :
\begin{equation}
    \ket{\psi^\text{DNS}}_{(\alpha)}=\sum_{n=-N}^{+\infty}\mathcal{C}_n^N\ket{\psi^\text{C}_{-n}}\otimes\ket{N+n}_{(\alpha)}
\end{equation}
And we go back to interaction picture:
\begin{equation}
    \ket{\psi^\text{DNS}}=\sum_{n=-N}^{+\infty}\mathcal{C}_n^N\ket{\psi^\text{C}_{-n}}\otimes\ket{\alpha,N+n}
\end{equation}
Thus the interaction with a DNS is a combination of 2 types of stimulated process: direct exchange of photon stimulated by $N$, and the modulation stimulated by the displacement $\alpha$. 

\section{Demodulation spectrum}\label{APP:demodulation_spectrum}

Let's study the full scattering matrix for two successive PINEM interactions, both represented by $\hat{S}_C(g_1)$ and $\hat{S}_C(g_2)$. 
According to \cite{echternkamp_ramsey-type_2016} :
\begin{equation}
    \hat{S}_C(g_1)\hat{S}_C(g_2)=\hat{S}_C(g_\text{tot})
\end{equation}
With $g_\text{tot}=g_1+g_2$.
Then the modulus of the total coupling is given by :
\begin{equation}
    |g_\text{tot}|=\sqrt{|g_1|^2+|g_2|^2+2|g_1||g_2|\text{cos}(\Delta\varphi)}
\end{equation}
With $\Delta\varphi=\text{arg}(g_1)-\text{arg}(g_2)$.
For $|g_1|=|g_2|=|g|$, then :
\begin{equation}
    |g_\text{tot}|=|g|\sqrt{2(\text{cos}(\Delta\varphi)+1)}.
\end{equation}
Thus, for $\Delta\varphi=0$, $|g_\text{tot}|=2|g|$, and for $\Delta\varphi=\pi$, $|g_\text{tot}|=0$.
Then, the final state for destructive interferences $\Delta\varphi=\pi$ is given by :
\begin{equation}
    \hat{\mathcal{D}}(\alpha)\hat{S}_Q\ket{p_0,0}=\sum_{n=0}^{+\infty}\mathcal{C}_n^0\ket{p_{-n}}\otimes\ket{\alpha,n}
\end{equation}

\section{Squeeze representation of the S-matrix} \label{APP:squeeze_representation_SQ}

\begin{equation}
    \hat{O}^{(\zeta)}=\hat{\mathcal{S}}(\zeta)^\dagger\hat{O}\hat{\mathcal{S}}(\zeta)
\end{equation}
With $\zeta=re^{i\varphi}$.
We want to compute the squeezing picture of the scattering operator $\hat{S}_Q$.
We use the following equation:
\begin{equation}
    \hat{\mathcal{D}}(\alpha)\hat{\mathcal{S}}(\zeta) = \hat{\mathcal{S}}(\zeta)\hat{\mathcal{D}}(\gamma)
\end{equation}
With $\gamma=\alpha\text{cosh}(r)+\alpha^*e^{i\varphi}\text{sinh}(r)$.
We can combine this relation with $\hat{S}_Q=\hat{\mathcal{D}}(g_0\hat{b})$, and we get : 
\begin{equation}
    \hat{S}_Q^{(\zeta)}=\hat{\mathcal{S}}^\dagger(\zeta)\hat{S}_Q\hat{\mathcal{S}}(\zeta)=\hat{\mathcal{D}}(\gamma_0\hat{\beta})
\end{equation}
With $\gamma_0\hat{\beta}=g_0\hat{b}\text{cosh}(r)+g_0^*\hat{b}^\dagger e^{i\varphi}\text{sinh}(r)$.
Then we have to find the good couple $\gamma_0, \hat{\beta}$.
Find instance, we could choose $\gamma_0=g_0$, and $\hat{\beta}=u\hat{b}+v\hat{b}^\dagger$,defined by the following Bogolioubov transform : 
\begin{equation}
    \begin{gathered}
        u=\text{cosh}(r)\\
        v=e^{i(\varphi-2\theta)}\text{sinh}(r)
    \end{gathered}
\end{equation}
With $\theta=\text{arg}(g_0)$.
We can look at the state that would be created by applying this operator :
\begin{equation}
    \hat{\beta}^n\ket{p_0}=\sum_{k=0}^n\binom{n}{k}u^kv^{n-k}\ket{p_{n-2k}}
\end{equation}
However, it seems that, because $\hat{\beta}\hat{\beta}^\dagger\neq\hat{Id}$, the power of $\hat{\beta}^n$ does not create a basis of the electron Hilbert space.
Thus, we cannot use these formalism to split the modulation and the spontaneous emission, as we did for the vacuum picture.
However, we can try to split the new scattering matrix in several unitary operator.
Thus : 
\begin{equation}
    \hat{S}_Q^\zeta=\text{exp}\left(\gamma_0u\hat{b}\hat{a}^\dagger-\gamma_0^*u^*\hat{b}^\dagger\hat{a}+\gamma_0v\hat{b}^\dagger\hat{a}^\dagger-\gamma_0^*v^*\hat{b}\hat{a}\right)
\end{equation}
We want to split in two exponential, one with the terms with $u$, one with the term with $v$.
We can use the following identity :
\begin{equation}
    \hat{\mathcal{D}}(a+b)=\text{exp}\left(\frac{a^*b-b^*a}{2}\right)\hat{\mathcal{D}}(a)\hat{\mathcal{D}}(b)
\end{equation}
One can set $a=\gamma_0v\hat{b}^\dagger$ and $b=\gamma_0u\hat{b}$, and it gives :
\begin{equation}
        \hat{S}_Q^\zeta=\underbrace{\text{exp}\left(g\hat{b}^{\dagger2}-g^*\hat{b}^{2}\right)}_{=\hat{S}_C^{2\omega}} \times \underbrace{\text{exp}\left(\nu_0\hat{b}^\dagger\hat{a}^\dagger-\nu_0^*\hat{b}\hat{a}\right)}_{=\hat{S}_{CR}}
        \times\underbrace{\text{exp}\left(\delta_0\hat{b}\hat{a}^\dagger-\delta_0^*\hat{b}^\dagger\hat{a}\right)}_{=\hat{S}_Q}
\end{equation}
Thus we have now three exponential operator. 
The first one $\hat{S}_C^{2\omega}$ has the same form as the classical modulation, but with a frequency of $2\omega$.
It acts only on the electronic part of the state, and $g=\gamma_0^2uv/2=-|g_0|^2e^{i\varphi}\text{sinh}(2r)/4$.
Then, the third one is also familiar, is it basically $\hat{S}_Q$, but with an effective coupling of $\delta_0=g_0\text{cosh}(r)$.
Then, the second exponential correspond to the counter-rotating terms with $\nu_0=g_0^*e^{i\theta}\text{sinh}(r)$.

\section{Free-electron scattering by a squeezed vacuum state in the squeeze picture} \label{SEC:IELS_SV_squeeze_picture}

Let's compute the final state step by step.
It we apply the first scattering matrix, it goes :
\begin{equation}
    \hat{S}_Q\ket{p_0,0}_{(\zeta)}=\sum_{n=0}^{+\infty}\mathcal{C}_n^0\ket{p_{-n},n}_{(\zeta)}
\end{equation}
Which is simply an EELS interaction. The index $(\zeta)$ means that the state is in squeeze picture. Then we have to apply the second scattering matrix $\hat{S}_{CR}$. One can notice:
\begin{equation}
    \hat{S}_{CR}\ket{p_N,M}_{(\zeta)}=\sum_{n=-M}^{+\infty}\mathcal{C}_n^M\ket{p_{N+n},M+n}_{(\zeta)}
\end{equation}
Which is an interaction with a Fock state, with the losses and the gains probabilities inverted.
Then :
\begin{equation}\label{eq:psi_inter}
    \hat{S}_{CR}\hat{S}_{Q}\ket{p_0,0}_{(\zeta)}=\sum_{n=0}^{+\infty}\sum_{k=-n}^{+\infty}\mathcal{C}_n^0\mathcal{C}_k^n\ket{p_{k-n},k+n}_{(\zeta)}
\end{equation}
We can push further the study of this intermediate state before applying the final modulation. 
Let's compute its density matrix $\hat{\rho}_\text{inter}$ :
\begin{equation}
        \hat{\rho}_\text{inter}^{(\zeta)}=\sum_{n,n'=0}^{+\infty}\sum_{k,k'=-n,-n'}^{+\infty}\mathcal{C}_n^0\mathcal{C}_{n'}^{0*}\mathcal{C}_k^n\mathcal{C}_{k'}^{n'*}
        \ket{p_{k-n},k+n}_{(\zeta)}\bra{p_{k'-n'},k'+n'}_{(\zeta)}
\end{equation}
Now let's take the partial trace along the photonic degree of freedom :
\begin{equation}
        \hat{\rho}_\text{inter}^{e}=\sum_{j=0}^{+\infty}\bra{j}\hat{\rho}_\text{inter}^{(\zeta)}\ket{j}_{(\zeta)}
        =\sum_{j=0}^{+\infty}\sum_{n,n'=0}^{+\infty}\sum_{k,k'=-n,-n'}^{+\infty}\mathcal{C}_n^0\mathcal{C}_{n'}^{0*}\mathcal{C}_k^n\mathcal{C}_{k'}^{n'*}
        \ket{p_{k-n}}\bra{p_{k'-n'}}\delta_{k+n,j}\delta_{k'+n',j}
\end{equation}
Thus the non-zero terms are the one which verify $j=k+n=k'+n'$, then we can eliminate $j$ and $k'$:
\begin{equation}
        \hat{\rho}_\text{inter}^{e}      =\sum_{n,n'=0}^{+\infty}\sum_{k=-n}^{+\infty}\mathcal{C}_n^0\mathcal{C}_{n'}^{0*}\mathcal{C}_k^n\mathcal{C}_{n+k-n'}^{n'*}\\
        \ket{p_{k-n}}\bra{p_{k+n-2n'}}
\end{equation}
Then we can change $\Tilde{k}=k+n$ and we obtain:
\begin{equation}
        \hat{\rho}_\text{inter}^e      =\sum_{n,n'=0}^{+\infty}\sum_{\Tilde{k}=0}^{+\infty}\mathcal{C}_n^0\mathcal{C}_{n'}^{0*}\mathcal{C}_{\Tilde{k}-n}^n\mathcal{C}_{\Tilde{k}-n'}^{n'*}
        \ket{p_{\Tilde{k}-2n}}\bra{p_{\Tilde{k}-2n'}}
\end{equation}
Then, we have to apply the last scattering matrix : the classical modulation $\hat{S}_C^{2\omega}$.
\begin{equation}
    \hat{S}_C^{2\omega}\ket{p_n}=\sum_{k=-\infty}^{+\infty}c_k\ket{p_{2k+n}}=\ket{\psi^{2\omega,C}_n}
\end{equation}
With $c_k=e^{ik\varphi}J_{k}(2|g|)$. Now let's add the above result to the equation \eqref{eq:psi_inter}:
\begin{equation}
    \begin{gathered}
        \ket{\psi^{SV}}_{(\zeta)}=\hat{S}_Q^{(\zeta)}\ket{p_0,0}=\sum_{n=0}^{+\infty}\sum_{\Tilde{k}=0}^{+\infty}\mathcal{C}_n^0\mathcal{C}_{\Tilde{k}-n}^n\ket{\psi^{2\omega,C}_{\Tilde{k}-2n},\Tilde{k}}_{(\zeta)}
    \end{gathered}
\end{equation}
Then if we go back to interaction picture:
\begin{equation}
    \begin{gathered}
        \ket{\psi^{SV}}=\sum_{n=0}^{+\infty}\sum_{k=-n}^{+\infty}\mathcal{C}_n^0\mathcal{C}_{\Tilde{k}-n}^n\ket{\psi^{2\omega,C}_{\Tilde{k}-2n}}\otimes\ket{\zeta,\Tilde{k}}
    \end{gathered}
\end{equation}
With $\ket{\zeta,\Tilde{k}}=\hat{\mathcal{S}}(\zeta)\ket{\Tilde{k}}$.
Then, if we take the partial trace of the final density matrix along the photonic degree of freedom, we get : 
\begin{equation}
        \hat{\rho}_{f}^e=\sum_{n,n'=0}^{+\infty}\sum_{\Tilde{k}=0}^{+\infty}\mathcal{C}_n^0\mathcal{C}_{n'}^{0*}\mathcal{C}_{\Tilde{k}-n}^n\mathcal{C}_{\Tilde{k}-n'}^{n'*}
        \ket{\psi^{2\omega,C}_{\Tilde{k}-2n}}\bra{\psi^{2\omega,C}_{\Tilde{k}-2n'}}
\end{equation}
We can now compute the expression of $P_k$, the probability to measure the momentum $p_k$:
\begin{equation}
    P_k=\bra{p_k}\hat{\rho}_{f}^e\ket{p_k}
\end{equation}
First let's compute the diagonal element of the matrix $\ket{\psi^{2\omega,C}_{\Tilde{k}-2n}}\bra{\psi^{2\omega,C}_{\Tilde{k}-2n'}}$:
\begin{equation}
    \begin{gathered}
        M_{kk}=\braket{p_k|\psi^{2\omega,C}_{\Tilde{k}-2n}}\braket{\psi^{2\omega,C}_{\Tilde{k}-2n'}|p_k}\\
        M_{kk}=\sum_{j,j'=-\infty}^{+\infty}c_jc_{j'}^*\braket{p_k|p_{\Tilde{k}-2n+2j}}\braket{p_{\Tilde{k}-2n'+2j'}|p_k}
    \end{gathered}
\end{equation}
Thus the none-zero terms are the one which verify $2j=k-\Tilde{k}+2n$ and $2j'=k-\Tilde{k}+2n'$. Since $j$ and $j'$ are relative integer, the difference $k-\Tilde{k}$ has to be even. Thus we can set $\Tilde{k}-k=2q$ with $q\in\mathbb{Z}$ and:
\begin{equation}
    M_{kk}=c_{n-q}c^*_{n'-q}
\end{equation}

\noindent Therefore, because $\Tilde{k}\geq0 \implies 2q\geq - k$  :
\begin{equation}
    P_k=\sum_{n,n'=0}^{+\infty}\sum_{q=\lceil - \frac{k}{2} \rceil}^{+\infty}\mathcal{C}_n^0\mathcal{C}_{n'}^{0*}\mathcal{C}_{2q+k-n}^n\mathcal{C}_{2q+k-n'}^{n'*}c_{n-q}c^*_{n'-q}
\end{equation}

\section{Free-electron scattering by a number state}\label{APP:PINEM_NBR_states}

\noindent In the low coupling limit ($g_0\ll1$), we can consider :
\begin{equation}
    \hat{S}_Q\approx 1+g_0\hat{b}\hat{a}^\dagger-g_0^*\hat{b}^\dagger\hat{a}
\end{equation}
We define the probability to measure the electron momentum $p_k$ after the interaction between an electron state $\ket{p_0}$ and the number state $\ket{N}$ by :
\begin{equation}
    P_k=\left|\bra{p_k,N-k}\hat{S}_Q\ket{p_0,N}\right|^2
\end{equation}
Thus if we use this scattering matrix to compute the electron spectrum after interaction with a number state $\ket{N}$ :
\begin{equation}
    P_1+P_{-1}=|g_0|^2(2N+1)\propto\braket{\hat{E}^2}_{\ket{N}}
\end{equation}
Thus the probability of interaction for a low coupling seems to be proportional to the field fluctuation of the initial photonic state.
The final electron-photon state after the interaction between an electron state $\ket{p_0}$ and the number state $\ket{N}$ is given by :
\begin{equation}
    \ket{\psi^\text{NBR}}=\hat{S}_\text{Q}\ket{p_0,N}= \sum_{n=-N}^{+\infty}\mathcal{C}_n^N\ket{p_{-n},N+n}
\end{equation}
The $\mathcal{C}_n^N$ coefficients have the same form as the coefficient of a displaced number states $\ket{\alpha,N}=\hat{\mathcal{D}}(\alpha=g_0)\ket{N}$ in the number state basis. 
Indeed :
\begin{equation}\label{eq:def CnN}
    \mathcal{C}_n^N=\sum_{j=0}^{+\infty}\bra{E_{-n},N+n}\frac{\left(g_0\hat{b}\hat{a}^\dagger-g_0^*\hat{b}^\dagger\hat{a}\right)^j}{j!}\ket{p_0,N}
\end{equation}
Then if we define $a_{n,N}$ by $\ket{\alpha,N}=\sum_{n=0}^{+\infty}a_{n,N}\ket{n}$, we have:
\begin{equation}\label{eq:def anN}
    a_{n,N}=\sum_{j=0}^{+\infty}\bra{n}\frac{\left(\alpha\hat{a}^\dagger-\alpha^{*}\hat{a}\right)^j}{j!}\ket{N}
\end{equation}
Thus by combining equations \eqref{eq:def CnN} and \eqref{eq:def anN} one can identify $\mathcal{C}_n^N=a_{N+n,N}$ for $\alpha=g_0$, and :
\begin{equation}\label{appendix:eq:C_n^n coeff}
    \mathcal{C}_n^N=\sqrt{\frac{N!}{(N+n)!}}g_0^ne^{-\frac{|g_0|^2}{2}}L^n_N(|g_0|^2)
\end{equation}

\begin{figure}[h!]
    \centering
    \includegraphics[width=0.4\columnwidth]{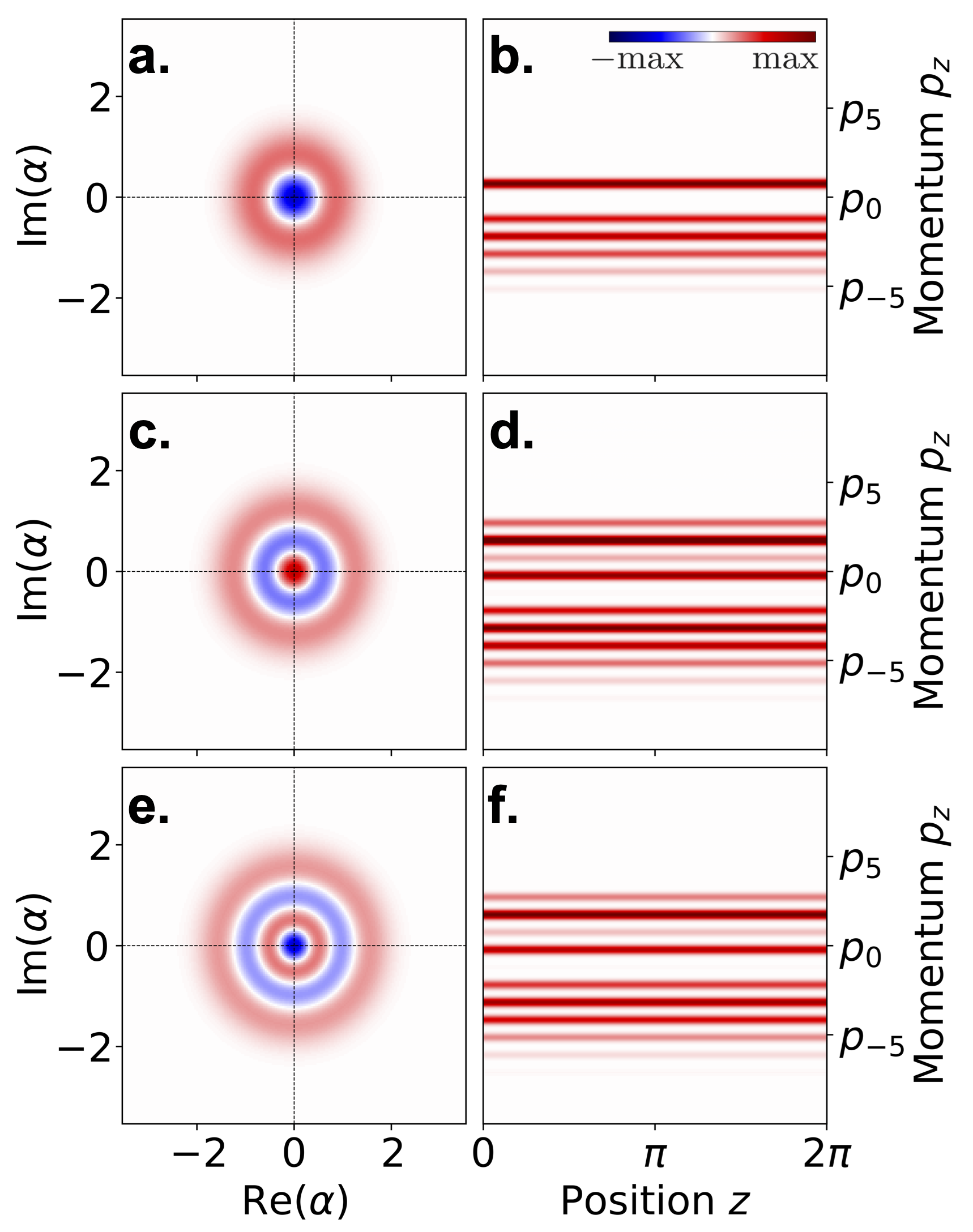}
    \caption{Initial photonic WF of \textbf{(a)} a $n=1$ \textbf{(c)} $n=2$ and \textbf{(e)} $n=3$ number states before their interaction with the electron. \textbf{(b,d,f)} Final electron WF after their scattering ($g_0=1$) with the corresponding photonic state shown on their left.}
   \label{Fig:figure2_app}
\end{figure}

\section{Optical states moments and phase symmetry} \label{APP:rotation_symmetry}

\noindent Let $\hat{\rho}^\text{ph}$ be the density matrix of an arbitrary photonic state. The m$^\text{th}$ moment of the state is given by:
\begin{equation}
    \braket{\hat{a}^m}=\Tr(\hat{\rho}^\text{ph} \hat{a}^m) = \sum_{k=0}^\infty \braket{k \vert \hat{\rho}^\text{ph} \hat{a}^m  \vert k}
\end{equation}

\noindent Since
\begin{equation}
    \hat{a}^m \ket{k} = \sqrt{\frac{k !}{(k-m)!}} \ket{k-m}
\end{equation}

\noindent with $k \geq m$, we obtain:
\begin{equation}
     \braket{\hat{a}^m}=\sum_{n=0}^\infty \sqrt{\frac{(n+m)!}{n!}} \rho^\text{ph}_{n,n+m}
\end{equation}

\noindent where we have set $\rho^\text{ph}_{n,n+m} \equiv \braket{n+m \vert \hat{\rho}^\text{ph} \vert n}$ and $n=k-m$. Besides, the phase-rotation operator of angle $\phi$ is defined as \cite{bartlett_reference_2007}:
\begin{equation}
    \hat{U}(\phi) = e^{-i\phi \hat{n}}
\end{equation}

\noindent which acts on a Fock state as $\hat{U}(\phi)\ket{n}=e^{-i n \phi} \ket{n}$. Therefore, rotating the coherence element $\rho^\text{ph}_{n,n+m}$ by an angle $\phi$ gives:
\begin{equation}
    \rho^\text{ph}_{n,n+m} \xrightarrow{\hat{U}(\phi)}  e^{-i m \phi}\rho^\text{ph}_{n,n+m}
\end{equation}

\noindent and consequently:
\begin{equation}
       \braket{\hat{a}^m} \xrightarrow{\hat{U}(\phi)}  e^{-i m \phi}\braket{\hat{a}^m}
\end{equation}

\end{document}